\documentclass[aps,prl,twocolumn,10pt,showpacs,preprintnumbers,amsmath,amssymb,superscriptaddress,longbibliography,nofootinbib]{revtex4-2}
\usepackage{hyperref}
\hypersetup{hidelinks, pdftitle={Can a Quantum Impurity Lose an Infinite Amount of Entropy upon Cooling?}, pdfauthor={Yuya Kusuki}}
\usepackage{graphicx}
\usepackage{xcolor}
\usepackage{braket}
\usepackage{mathtools}
\usepackage{tikz}
\usepackage[T1]{fontenc}
\usepackage{lmodern}
\usepackage{microtype}
\usepackage{needspace}

\newcommand{\bb}[1]{\mathbb{#1}}

\def\tr{\operatorname{Tr}}

\renewcommand{\ket}[1]{\lvert #1\rangle}
\renewcommand{\bra}[1]{\langle #1\rvert}
\newcommand{\vac}{\ket{0}}
\newcommand{\mi}{I^{(3)}}
\newcommand{\norm}[1]{\left\lVert #1\right\rVert}

\begin{document}
\preprint{KYUSHU-HET-398}
\preprint{RIKEN-iTHEMS-Report-26}
\title{Can a Quantum Impurity Lose an Infinite Amount of Entropy upon Cooling?}

\author{Yuya Kusuki}\email[]{kusuki.yuya@phys.kyushu-u.ac.jp}
\affiliation{\it Institute for Advanced Study, Kyushu University, Fukuoka 819-0395, Japan}
\affiliation{\it Department of Physics, Kyushu University, Fukuoka 819-0395, Japan}
\affiliation{\it RIKEN Center for Interdisciplinary Theoretical and Mathematical Sciences (iTHEMS), Wako, Saitama 351-0198, Japan}
\affiliation{\it JST, PRESTO, Kawaguchi, Saitama 332-0012, Japan}

\begin{abstract}
Friedan and Konechny asked whether a quantum impurity can lose an infinite amount of entropy upon cooling. We show that the loss from any fixed initial temperature is finite for local boundary flows in unitary conformal field theories in two dimensions. We derive a lower bound on the boundary entropy from bulk data alone. At every temperature $T$, $s_B(T)\geq-\mi(1/2)-1.27c$, where $c$ is the central charge and $\mi(1/2)$ is the third R\'enyi mutual information of two intervals at cross ratio $1/2$ in the bulk vacuum. A family of conformal boundaries in symmetric orbifolds attains this bound to leading order at large $c$, establishing the optimal coefficient of the mutual information. The boundary heat capacity also vanishes as $T\to0$ without assuming a conformal infrared endpoint.
\end{abstract}
\maketitle
\raggedbottom

\paragraph*{Introduction---}Can a quantum impurity lose an infinite amount of entropy upon cooling? For a critical chain with an impurity at one end, let $B$ denote the boundary condition at that end and $s_B(T)$ its contribution to the thermal entropy. Affleck and Ludwig conjectured that the boundary entropy decreases between conformal fixed points~\cite{AffleckLudwig,ALperturbative}. Friedan and Konechny proved this $g$-theorem by showing that $s_B(T)$ decreases on cooling~\cite{FKgradient} (see also the holographic~\cite{YamaguchiG,TakayanagiBCFT,FujitaBCFT} and entropic~\cite{CasiniG,HarperG} formulations and the extension to line defects in higher dimensions~\cite{CuomoLine,CasiniLine}). They asked whether the total decrease remains finite as $T\to0$~\cite{FKinfrared}.

When $B$ is conformal, $s_B=\log g_B$, where the Affleck--Ludwig $g$-function $g_B\coloneqq \langle0|B\rangle$ is the overlap of the corresponding boundary state $\ket{B}$ with the bulk vacuum~\cite{AffleckLudwig}. For $c\geq1$, the annulus bootstrap bounds $\log g_B$ from below if all nonidentity bulk scalar primaries have dimensions above $(c-1)/12$~\cite{FKS}. In the Monster theory, the sharp bound $g_B\geq1$ was conjectured numerically~\cite{FKSMonster} and proved analytically~\cite{CMW}. Combining the annulus and correlator bootstrap equations can strengthen the bounds on $\log g_B$~\cite{MR}. For two conformal boundaries, crossing symmetry constrains their entropy difference in terms of boundary scaling dimensions~\cite{FHKT}.

We show that the entropy loss upon cooling from any fixed temperature is finite for an impurity coupled to a compact, unitary bosonic conformal field theory. The central charge and the third R\'enyi mutual information of two intervals in the bulk vacuum give a lower bound on $s_B(T)$ throughout the boundary renormalization group (RG) flow. The same lower bound thus applies to every local boundary condition of that theory, without assuming a conformal infrared endpoint. If an experiment or simulation determines the impurity entropy at a temperature $T_0$, these bulk data bound how much more entropy the impurity can lose below $T_0$. Conversely, the impurity entropy sets a lower bound on the mutual information in the ground state without the impurity.

\paragraph*{A lower bound at every temperature---}Consider a compact, unitary bosonic conformal field theory (CFT) with central charges $c_L=c_R=c$. Let $S_{BB}(L,T)$ be the thermal entropy of a strip of width $L$ with the same local, unitary boundary condition $B$ at both ends. Subtracting the bulk entropy and dividing by two gives the entropy of a single boundary in the long-strip limit,
\begin{equation}
 s_B(T)\coloneqq \tfrac12\lim_{L\to\infty}\left[S_{BB}(L,T)-\frac{\pi c}{3}LT\right].\label{eq:subtraction}
\end{equation}
We find that along any boundary RG flow to which the Friedan--Konechny gradient formula applies~\cite{FKgradient,FKinfrared}, the boundary entropy satisfies
\begin{equation}
 s_B(T)\geq-\mi(1/2)-1.27c \qquad (T>0).\label{eq:bound}
\end{equation}
Here $\mi(1/2)$ is the third R\'enyi mutual information between the disjoint intervals $[x_1,x_2]$ and $[x_3,x_4]$ in the bulk vacuum on the infinite line. We fix their cross ratio $x\coloneqq x_{12}x_{34}/(x_{13}x_{24})$ at $1/2$, where $x_{ij}\coloneqq x_i-x_j$. We also show that the unit coefficient of $-\mi(1/2)$ in Eq.~\eqref{eq:bound} is optimal. A conformal boundary of the symmetric orbifold of $N$ Ising models saturates the bound to leading order at large $N$. For this boundary, $-s_B$ and $\mi(1/2)$ have the same leading term, $\tfrac12 N\log N$, while $c=N/2$.

Since $s_B(T)$ decreases on cooling, the lower bound~\eqref{eq:bound} guarantees a finite residual boundary entropy $s_B(0)\coloneqq \lim_{T\to0^+}s_B(T)$. In terms of the boundary heat capacity $C_B(T)\coloneqq T\,\partial_T s_B(T)$, the entropy loss from $T_0>0$ to zero satisfies
\begin{align}
 0\leq s_B(T_0)-s_B(0)&=\int_0^{T_0}\frac{C_B(T)}{T}\,dT\nonumber\\
 &\leq s_B(T_0)+\mi(1/2)+1.27c.\label{eq:loss}
\end{align}
To see why the bound depends on $s_B(T_0)$, add a decoupled impurity with $m$ levels in an energy window much narrower than $T_0$ and a unique ground state. It contributes nearly $\log m$ to the initial entropy and zero to the residual entropy, so the loss can be arbitrarily large at fixed bulk CFT.

\paragraph*{How much bulk information is needed?---}Why must the lower bound in Eq.~\eqref{eq:bound} involve bulk data beyond the central charge? The compact free boson provides a simple illustration. Its central charge is $c=1$ at every compactification radius $R$, yet the entropy of a Dirichlet boundary becomes arbitrarily negative as $R$ increases. The compact scalar field $X$ has period $2\pi R$, and we use units in which the self-dual radius is $R=1$. At a Neumann boundary, $\cos(X/R)$ has scaling dimension $1/R^2$. For $R>1$, it is relevant and drives a flow to Dirichlet~\cite{FSW}. The corresponding $g$-functions are~\cite{FKinfrared}
\begin{equation}
 g_{\mathrm N}=2^{-1/4}\sqrt{R},\qquad g_{\mathrm D}=2^{-1/4}/\sqrt{R}.\label{eq:boson}
\end{equation}
At each fixed $R>1$, the flow loses a finite entropy $\log(g_{\rm N}/g_{\rm D})=\log R$. Across this family, the residual entropy $s_{\rm D}=-\tfrac12\log R-\tfrac14\log 2$ has no finite lower bound.

For two intervals in the bulk vacuum, the momentum and winding sums give $\mi(1/2)=\log R+O(1)$ at large $R$~\cite{CCT}, so $s_{\rm D}=-\tfrac12\mi(1/2)+O(1)$. At the self-dual radius, $-s_{\rm D}=\tfrac14\log 2$ exceeds $\mi(1/2)=\tfrac29\log 2$. For $N$ independent self-dual bosons with Dirichlet boundary conditions, additivity gives $c=N$ and $-s_B-\mi(1/2)=(c/36)\log 2$, so the $c$ term in Eq.~\eqref{eq:bound} cannot be replaced by $o(c)$.

\paragraph*{Relating the boundary partition function to a vacuum overlap---}Let $H_{BB}(L)$ be the Hamiltonian on a strip of width $L$ with boundary condition $B$ at both ends. On a circle of circumference $L$, the bulk Hamiltonian is $H_{\mathrm{bulk}}(L)=(2\pi/L)(L_0+\bar L_0-c/12)$. For the cylinder of length $L$ and circumference $\beta\coloneqq 1/T$, the open and closed channels give
\begin{equation}
 Z(L,\beta)\coloneqq \tr e^{-\beta H_{BB}(L)}=\bra{B_\beta}e^{-L H_{\mathrm{bulk}}(\beta)}\ket{B_\beta}.\label{eq:strip}
\end{equation}
Away from a boundary RG fixed point, the boundary state $\ket{B_\beta}$ can depend on the circumference $\beta$ even at fixed boundary couplings. Its overlap with the bulk vacuum gives the boundary partition function $z_B(\beta)\coloneqq \langle0|B_\beta\rangle$~\cite{FKinfrared}.

In the long-strip limit, the vacuum dominates $Z(L,\beta)$ and determines the boundary free energy. At finite width, excited states also contribute, and the fraction of $Z(L,\beta)$ that comes from the vacuum depends on $B$. To bound the boundary entropy, we will relate this vacuum fraction to the mutual information of two intervals in the bulk vacuum.

\definecolor{replicaInk}{RGB}{42,75,94}
\definecolor{replicaHalfFill}{RGB}{207,222,231}
\definecolor{replicaCutInk}{RGB}{12,104,104}
\definecolor{replicaRimInk}{RGB}{65,92,137}
\definecolor{physicalBInk}{RGB}{184,75,12}
\tikzset{physical B/.style={draw=physicalBInk,line width=1.1pt}}
\newcommand{\stripCutGlyph}[1]{\vcenter{\hbox{\begin{tikzpicture}[x=1pt,y=1pt,line cap=round,line join=round]
  \ifnum#1=0
    \path[fill=black!3] (0,7)--(46,7) arc[start angle=90,end angle=-90,x radius=2.8pt,y radius=7pt] --(0,-7) arc[start angle=-90,end angle=-270,x radius=2.8pt,y radius=7pt] --cycle;
    \draw[replicaInk,line width=.65pt] (0,7)--(23,7) (0,-7)--(23,-7);
    \draw[physical B,fill=white] (0,0) ellipse[x radius=2.8pt,y radius=7pt];
  \fi
  \path[fill=replicaHalfFill] (23,7)--(46,7) arc[start angle=90,end angle=-90,x radius=2.8pt,y radius=7pt] --(23,-7) arc[start angle=-90,end angle=90,x radius=2.8pt,y radius=7pt] --cycle;
  \draw[replicaInk,line width=.65pt] (23,7)--(46,7) (23,-7)--(46,-7);
  \draw[physical B] (46,7) arc[start angle=90,end angle=-90,x radius=2.8pt,y radius=7pt];
  \draw[physical B,line width=.7pt,dash pattern=on .9pt off 1pt] (46,7) arc[start angle=90,end angle=270,x radius=2.8pt,y radius=7pt];
  \ifnum#1=1
    \draw[replicaCutInk,fill=white,line width=1pt] (23,0) ellipse[x radius=2.8pt,y radius=7pt];
    \node[inner sep=0pt] at (35.6,0) {$\scriptstyle L/2$};
    \node[anchor=west,inner sep=1pt,text=physicalBInk] at (49,0) {$\scriptstyle B$};
  \else
    \draw[replicaCutInk,line width=.85pt] (23,7) arc[start angle=90,end angle=-90,x radius=2.8pt,y radius=7pt];
    \draw[replicaCutInk,line width=.45pt,dash pattern=on 1pt off 1pt] (23,7) arc[start angle=90,end angle=270,x radius=2.8pt,y radius=7pt];
  \fi
\end{tikzpicture}}}}

To extract the vacuum fraction, we cut the cylinder midway between its ends and define the normalized state
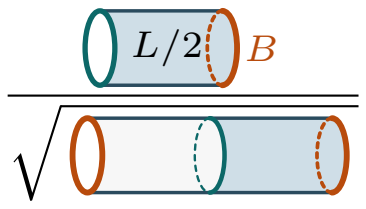
\begin{equation}
 \ket{\psi_\beta}\coloneqq \frac{\stripCutGlyph{1}}{\sqrt{\,\stripCutGlyph{0}\,}}=\frac{e^{-L H_{\mathrm{bulk}}(\beta)/2}\ket{B_\beta}}{\sqrt{Z(L,\beta)}}.\label{eq:normalizedstate}
\end{equation}
In the numerator, the shaded right half propagates $\ket{B_\beta}$ a distance $L/2$ to the cut. Both ends carry the same boundary condition $B$, shown in orange throughout, so the left half prepares the adjoint bra. The full cylinder under the square root thus gives the squared norm $Z(L,\beta)$.

The vacuum fraction is the squared modulus of the overlap $a_0(\beta)\coloneqq \langle0|\psi_\beta\rangle$. Using the vacuum energy $E_{\rm vac}=-\pi c/(6\beta)$, we find
\begin{equation}
 |a_0(\beta)|^2=\frac{e^{\pi cL/(6\beta)}|z_B(\beta)|^2}{Z(L,\beta)}.\label{eq:fraction}
\end{equation}
After bounding $a_0(\beta)$ from below, we will differentiate Eq.~\eqref{eq:fraction} at fixed $L/\beta$ to relate the overlap to the boundary entropy.

\paragraph*{Bounding the vacuum overlap with three replicas---}To bound $a_0(\beta)$ in terms of the bulk mutual information, we cut the genus-two replica surface in half and sew the half-cylinder preparing $\bra{\psi_\beta}$ to one of the resulting circles. Let $\rho_A$ be the reduced density matrix of a region $A$ in the bulk vacuum. For the two disjoint intervals $A_1\coloneqq [x_1,x_2]$ and $A_2\coloneqq [x_3,x_4]$, the R\'enyi entropy and mutual information are
\begin{align}
 S^{(n)}(A)&\coloneqq \frac{1}{1-n}\log\tr\rho_A^n,\label{eq:renyientropy}\\
 I^{(n)}(x)&\coloneqq S^{(n)}(A_1)+S^{(n)}(A_2)-S^{(n)}(A_1\cup A_2).\label{eq:mi}
\end{align}
For three replicas, this gives
\begin{equation}
 \frac{\tr\rho_{A_1\cup A_2}^{3}}{\tr\rho_{A_1}^{3}\,\tr\rho_{A_2}^{3}}=e^{2\mi(x)}.\label{eq:cycle}
\end{equation}
Each trace sews three copies cyclically along the corresponding intervals~\cite{CCT}. At $x=1/2$, reflection in a circle in the complex plane exchanges $A_1$ and $A_2$. The replica twist and antitwist fields inside the circle induce inverse permutations of the sheets, so the circle lifts to three disjoint circles. These three circles separate the genus-two replica surface into two halves exchanged by reflection. Capping either half with three disks gives the single-interval replica sphere~\cite{CCT,CCY}. Thus each half is a pair of pants.

\newcommand{\replicaSurfacePath}{(0,16) .. controls (-28,16) and (-28,-16) .. (0,-16) -- (0,-10) .. controls (-8,-10) and (-13,-9) .. (-13,-7) .. controls (-13,-5) and (-8,-4) .. (0,-4) -- (0,4) .. controls (-8,4) and (-13,5) .. (-13,7) .. controls (-13,9) and (-8,10) .. (0,10) -- cycle}
\newcommand{\replicaDouble}{\tikz[x=1pt,y=1pt,baseline=-.5ex,line cap=round]{%
  \path[fill=replicaHalfFill] \replicaSurfacePath;
  \begin{scope}[xscale=-1]\path[fill=black!6] \replicaSurfacePath;\end{scope}
  \draw[replicaInk,line width=.6pt] (0,16) .. controls (-28,16) and (-28,-16) .. (0,-16) .. controls (28,-16) and (28,16) .. cycle;
  \foreach \y in {-7,7}{\draw[replicaInk,line width=.5pt] (0,\y-3) .. controls (-8,\y-3) and (-13,\y-2) .. (-13,\y) .. controls (-13,\y+2) and (-8,\y+3) .. (0,\y+3) .. controls (8,\y+3) and (13,\y+2) .. (13,\y) .. controls (13,\y-2) and (8,\y-3) .. cycle;}
  \foreach \y/\h in {-13/3,0/4,13/3}{%
    \draw[replicaRimInk,line width=.65pt] (0,\y+\h) arc[start angle=90,end angle=-90,x radius=1.45pt,y radius=\h pt];
    \draw[replicaRimInk,line width=.5pt,dash pattern=on 1pt off .8pt] (0,\y+\h) arc[start angle=90,end angle=270,x radius=1.45pt,y radius=\h pt];}
}}
\newcommand{\replicaHalf}[3]{\tikz[x=1pt,y=1pt,baseline=-.5ex,line cap=round]{%
  \filldraw[fill=replicaHalfFill,draw=replicaInk,line width=.55pt] \replicaSurfacePath;
  \foreach \y/\h in {-13/3,0/4,13/3}{\draw[fill=white,draw=replicaRimInk,line width=.65pt] (0,\y) ellipse [x radius=1.6pt,y radius=\h pt];}
  \node[anchor=west,inner sep=.6pt] at (2,13) {$\scriptstyle #1$};
  \node[anchor=west,inner sep=.6pt] at (2,0) {$\scriptstyle #2$};
  \node[anchor=west,inner sep=.6pt] at (2,-13) {$\scriptstyle #3$};
}}

An empty disk prepares the vacuum. With the vacuum on all three circles, the path integral on the half containing $A_r$ gives $\tr\rho_{A_r}^3$. We normalize each half by its corresponding trace so that sewing reproduces the ratio in Eq.~\eqref{eq:cycle}. Let $i$, $j$, and $k$ label the bulk states on the three circles, one state per circle. Since reflection exchanges the two halves, their amplitudes for each triple $(i,j,k)$ are complex conjugates. Summing over a complete orthonormal basis on each circle then gives
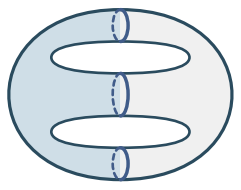

\begin{equation}
 \replicaDouble \;=\; \sum_{i,j,k}\left|\replicaHalf{i}{k}{j}\right|^2 \;=\; e^{2\mi(1/2)}.\label{eq:sewingdiagram}
\end{equation}

\tikzset{replicaStateEdge/.style={draw=replicaCutInk,line width=1.45pt}}
\newcommand{\replicaOutputPath}{(0,16) .. controls (-28,16) and (-28,-16) .. (0,-16) -- (0,-10) .. controls (-8,-10) and (-13,-9) .. (-13,-7) .. controls (-13,-5) and (-8,-4) .. (2.2,-4) -- (2.2,4) .. controls (-8,4) and (-13,5) .. (-13,7) .. controls (-13,9) and (-8,10) .. (0,10) -- cycle}
\newcommand{\replicaPantsState}[2]{\tikz[x=1pt,y=1pt,baseline=-.5ex,line cap=round,line join=round]{%
  \shade[left color=replicaInk!25!replicaHalfFill,middle color=replicaHalfFill!60!white,right color=replicaHalfFill] \replicaOutputPath;
  \draw[replicaInk,line width=.55pt] \replicaOutputPath;
  \foreach \y/\h in {13/3,-13/3}{%
    \draw[fill=white,draw=replicaRimInk,line width=.65pt] (0,\y) ellipse [x radius=1.6pt,y radius=\h pt];}
  \draw[replicaStateEdge,fill=white] (2.2,0) ellipse[x radius=2.05pt,y radius=4pt];
  \node[anchor=west,inner sep=.6pt] at (2,13) {$\scriptstyle #1$};
  \node[anchor=west,inner sep=.6pt] at (2,-13) {$\scriptstyle #2$};}}
\newcommand{\replicaRoundBody}[1][replicaStateEdge]{%
  \draw[fill=replicaHalfFill!52!white,#1] (0,0) circle[radius=16.6pt];}
\newcommand{\replicaRoundInput}[2]{%
  \draw[draw=replicaRimInk,fill=white,line width=.65pt] (0,#1) circle[radius=6.25pt];
  \node[inner sep=0pt] at (0,#1) {$\scriptstyle #2$};}
\newcommand{\replicaRoundPants}[2]{\tikz[x=1pt,y=1pt,baseline=-.5ex]{%
  \replicaRoundBody
  \replicaRoundInput{8.3}{#1}\replicaRoundInput{-8.3}{#2}}}

To attach the half-cylinder, we first map the replica pair of pants in Eq.~\eqref{eq:sewingdiagram} conformally to a disk with two round holes.
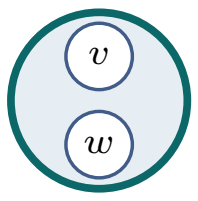

\begin{equation}
 P(v,w)\coloneqq\replicaRoundPants{v}{w} \xleftarrow{\;\mathrm{map}\;} \replicaPantsState{v}{w}.\label{eq:pstate}
\end{equation}
The bold contour marks the middle circle of the pair of pants and its image, the outer rim of the disk. With $v$ in the upper hole and $w$ in the lower hole, the path integral prepares the state $P(v,w)\in\mathcal H_{\rm bulk}$ on that rim. Filling both round holes with vacuum disks leaves a disk, so we may normalize $P(\vac,\vac)=\vac$.

With $P_{ijk}\coloneqq \langle k|P(i,j)\rangle$, sewing the disk with two round holes to its mirror gives the squared Hilbert--Schmidt norm $\norm{P}_{\rm HS}^2\coloneqq \sum_{i,j,k}|P_{ijk}|^2$. This double is conformally equivalent to the genus-two replica surface in Eq.~\eqref{eq:sewingdiagram}. We normalize each pair of pants by its amplitude with the vacuum on all three circles. The map in Eq.~\eqref{eq:pstate} reparametrizes the circles, so a disk that prepares the vacuum in the replica coordinate need not prepare the vacuum in the round coordinate. In Sec.~\ref{sm:vacnorm} of the Supplemental Material~\cite{Supplement}, we compare the two vacuum normalizations and find
\begin{equation}
 \mi(1/2)=\log\norm{P}_{\rm HS}+\frac{c}{24}I^{\rm L}(\Omega_{\rm rep}).\label{eq:pantsnorm}
\end{equation}
Here $\Omega_{\rm rep}$ is the replica pair of pants obtained by removing the three vacuum disks from the single-interval replica sphere, and $I^{\rm L}(\Omega_{\rm rep})$ is its generalized Loewner energy. This energy is nonnegative and vanishes precisely when all three boundary curves are circles~\cite[Theorem~A(b)]{Luo}. Equation~\eqref{eq:pantsnorm} therefore gives
\begin{equation}
 \log\norm{P}_{\rm HS}\leq\mi(1/2).\label{eq:pantsnormbound}
\end{equation}

\newcommand{\repPair}[3][]{\tikz[x=1pt,y=1pt,baseline=-.5ex,line cap=round,line join=round]{%
  \filldraw[fill=replicaHalfFill,draw=replicaInk,line width=.55pt] \replicaSurfacePath;
  \foreach \y in {-13,13}{%
    \draw[fill=white,draw=replicaRimInk,line width=.65pt] (0,\y) ellipse [x radius=1.6pt,y radius=3pt];}
  \path[shade,top color=replicaHalfFill,middle color=replicaHalfFill!40!white,bottom color=replicaInk!55!replicaHalfFill]
    (0,4) -- (6,4) arc[start angle=90,end angle=270,x radius=1.6pt,y radius=4pt] -- (0,-4) arc[start angle=270,end angle=90,x radius=1.6pt,y radius=4pt] -- cycle;
  \draw[replicaInk,line width=.55pt] (0,4)--(6,4) (0,-4)--(6,-4);
  \draw[replicaInk,line width=.4pt] (0,4) arc[start angle=90,end angle=270,x radius=1.6pt,y radius=4pt];
  \draw[physical B,fill=white] (6,0) ellipse [x radius=1.6pt,y radius=4pt];
  \draw[replicaInk,line width=.5pt,dash pattern=on 1.5pt off 1.15pt,#1] (-20.9,0)--(4.4,0);
  \node[anchor=west,inner sep=.6pt] at (2,13) {$\scriptstyle #2$};
  \node[anchor=west,inner sep=.6pt] at (2,-13) {$\scriptstyle #3$};
  \node[anchor=west,inner sep=.6pt,text=physicalBInk] at (8.3,0) {$\scriptstyle B$};}}
\newcommand{\replicaRoundSewn}[2]{\tikz[x=1pt,y=1pt,baseline=-.5ex,line cap=round]{%
  \draw[physical B,fill=replicaHalfFill!85!replicaInk] (0,0) circle[radius=20.8pt];
  \replicaRoundBody[draw=replicaInk,line width=.44pt]
  \replicaRoundInput{8.3}{#1}\replicaRoundInput{-8.3}{#2}
  \draw[replicaCutInk,line width=.65pt,dash pattern=on 2pt off 1.3pt] (-20.8,0)--(20.8,0);
  \node[inner sep=.5pt,anchor=south west,text=physicalBInk] at (14.7,14.7) {$\scriptstyle B$};}}
\newcommand{\replicaCutDisks}[4]{\tikz[x=1pt,y=1pt,baseline=-.5ex,line cap=round,line join=round]{%
  \foreach \side/\offset/\insertion/\cutstate in {1/5.2/{#1}/{#3},-1/-5.2/{#2}/{#4}}{%
    \begin{scope}[yshift=\offset pt,yscale=\side]
      \path[fill=replicaHalfFill!85!replicaInk] (20.8,0) arc[start angle=0,end angle=180,radius=20.8pt] -- cycle;
      \path[fill=replicaHalfFill!52!white] (16.6,0) arc[start angle=0,end angle=180,radius=16.6pt] -- cycle;
      \draw[physical B] (20.8,0) arc[start angle=0,end angle=180,radius=20.8pt];
      \draw[replicaInk,line width=.44pt] (16.6,0) arc[start angle=0,end angle=180,radius=16.6pt];
      \replicaRoundInput{8.3}{\insertion}
      \draw[replicaStateEdge] (-20.8,0)--(20.8,0);
      \node[anchor=west,inner sep=.6pt,text=replicaCutInk] at (22,0) {$\scriptstyle\cutstate$};
    \end{scope}}}}

To relate the bound on $\norm{P}_{\rm HS}$ to the vacuum overlap, we sew the half-cylinder preparing $\bra{\psi_\beta}$ to the outer rim in Eq.~\eqref{eq:pstate}. With the vacuum in both holes, $P(\vac,\vac)=\vac$, so the amplitude is $\langle\psi_\beta|0\rangle=a_0(\beta)^*$. To express the amplitude as an inner product, we cut the disk along its axis of reflection.
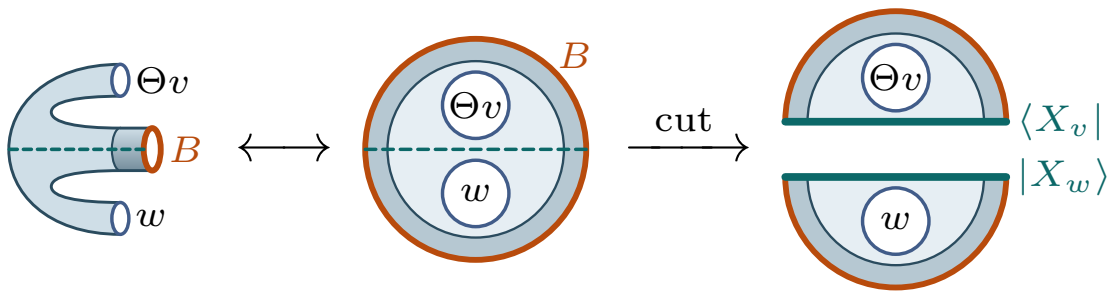
\begin{equation}
 \repPair[replicaCutInk,line width=.68pt]{\Theta v}{w} \;\longleftrightarrow\; \replicaRoundSewn{\Theta v}{w} \;\xrightarrow{\ \mathrm{cut}\ }\; \replicaCutDisks{\Theta v}{w}{\bra{X_v}}{\ket{X_w}}\label{eq:cutgeometry}
\end{equation}
In the middle diagram, the shaded annulus is the half-cylinder of length $L/2$, with $B$ on its outer rim. We choose the disk coordinate so that the reflection $\Theta$ exchanging the two holes acts as $z\mapsto\bar z$ across the dashed diameter (Sec.~\ref{sm:reflection}). Since the polar angle on $B$ is $2\pi\tau_{\rm E}/\beta$, this reflection reverses Euclidean time. In the diagram on the right, the lower half-disk with insertion $w$ prepares $\ket{X_w}$ on its straight edge, an interval with both ends on $B$. Both semicircles carry the same boundary interaction, so reflection takes the lower half with insertion $v$ to the upper half with insertion $\Theta v$ and state $\bra{X_v}$. The two half-disks thus give the inner product
\begin{equation}
 \bra{\psi_\beta}P(\Theta v,w)=\langle X_v|X_w\rangle .\label{eq:cutinnerproduct}
\end{equation}
For any unit state $v$, the Cauchy--Schwarz inequality gives $\lvert\langle X_0|X_v\rangle\rvert^2\leq\norm{X_0}^2\norm{X_v}^2$. Sewing each half to its reflection gives the two squared norms,
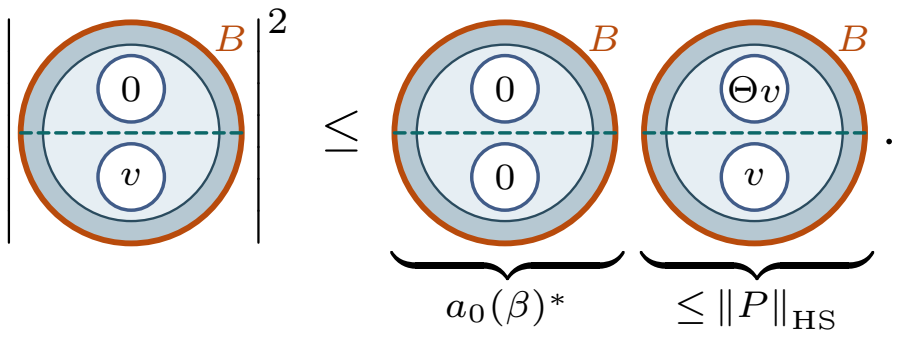
\begin{equation}
 \left|\replicaRoundSewn{0}{v}\right|^2
 \;\leq\; \underbrace{\replicaRoundSewn{0}{0}}_{a_0(\beta)^*}\,
           \underbrace{\replicaRoundSewn{\Theta v}{v}}_{\leq\,\norm{P}_{\rm HS}} .
 \label{eq:cs}
\end{equation}
The first factor is $\norm{X_0}^2=a_0(\beta)^*$, so the vacuum overlap is real and nonnegative. For the second factor, Eq.~\eqref{eq:cutinnerproduct} gives $\norm{X_v}^2=\langle\psi_\beta|P(\Theta v,v)\rangle$. We choose orthonormal bases on the upper hole, the lower hole, and the outer rim with $\Theta v$, $v$, and $\psi_\beta$ as their respective first vectors. Then $\norm{X_v}^4$ is one term in the sum for $\norm{P}_{\rm HS}^2$, so $\norm{X_v}^2\leq\norm{P}_{\rm HS}$.

\newcommand{\replicaTransfer}[1]{\tikz[x=1pt,y=1pt,baseline=-.5ex,line cap=round,line join=round]{%
  \def\cappedPants{(0,16) .. controls (-28,16) and (-28,-16) .. (0,-16) -- (0,-10) .. controls (-8,-10) and (-13,-9) .. (-13,-7) .. controls (-13,-5) and (-8,-4) .. (2.2,-4) -- (2.2,4) .. controls (-8,4) and (-13,5) .. (-13,7) .. controls (-13,9) and (-8,10) .. (0,10) .. controls (5.2,10) and (5.2,16) .. (0,16) -- cycle}%
  \shade[left color=replicaInk!25!replicaHalfFill,middle color=replicaHalfFill!60!white,right color=replicaHalfFill] \cappedPants;
  \draw[replicaInk,line width=.55pt] \cappedPants;
  \draw[replicaInk!60!replicaHalfFill,line width=.35pt,dash pattern=on .8pt off .85pt] (0,16) arc[start angle=90,end angle=270,x radius=1.6pt,y radius=3pt];
  \foreach \y/\h in {-13/3}{%
    \draw[fill=white,draw=replicaRimInk,line width=.65pt] (0,\y) ellipse [x radius=1.6pt,y radius=\h pt];}
  \draw[replicaStateEdge,fill=white] (2.2,0) ellipse[x radius=2.05pt,y radius=4pt];
  \node[anchor=west,inner sep=.6pt] at (2,-13) {$\scriptstyle #1$};}}
\newcommand{\replicaRoundCapped}[1]{\tikz[x=1pt,y=1pt,baseline=-.5ex]{%
  \replicaRoundBody
  \replicaRoundInput{-8.3}{#1}}}

To obtain a lower bound on $a_0(\beta)$ from Eq.~\eqref{eq:cs}, we choose $v$ so that $\bra{\psi_\beta}P(\vac,v)$ becomes an expectation value of radial evolution. Filling the upper hole with the vacuum leaves an annulus through which $v$ propagates to the outer rim. A M\"obius transformation preserving the unit disk takes the inner circle $|z|=e^{-\ell}$ to the boundary of the lower hole. Let $U$ denote the unitary that implements this transformation on states on the outer rim. In the coordinate that this map induces on the lower hole, the state on the outer rim is
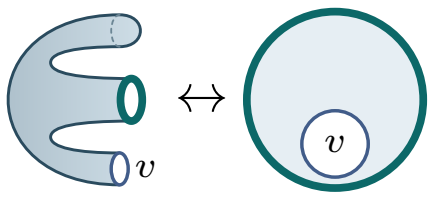
\begin{equation}
 \replicaTransfer{v} \leftrightarrow \replicaRoundCapped{v} = P(\vac,v) = Ue^{-\ell D}\ket{v}.\label{eq:transferdiagram}
\end{equation}
Here $D\coloneqq L_0+\bar L_0$ generates radial evolution across the concentric annulus. Sewing the half-cylinder to the annulus pairs $e^{-\ell D}\ket{v}$ with $\bra{\psi_\beta}U$. We therefore choose $\ket{v}=U^\dagger\ket{\psi_\beta}$ so that the amplitude is the expectation value $\bra{v}e^{-\ell D}\ket{v}$. Writing $\langle A\rangle_\beta\coloneqq\bra{\psi_\beta}A\ket{\psi_\beta}$, we obtain
\begin{equation}
 a_0(\beta)\norm{P}_{\rm HS}\geq\langle Ue^{-\ell D}U^\dagger\rangle_\beta^2\geq e^{-2\ell\langle UDU^\dagger\rangle_\beta}.\label{eq:annulusjensen}
\end{equation}
The upper bound follows from Eq.~\eqref{eq:cs}, since Eq.~\eqref{eq:transferdiagram} gives
\begin{equation}
 \bigl|\langle\psi_\beta|P(\vac,v)\rangle\bigr|^2=\bigl\langle Ue^{-\ell D}U^\dagger\bigr\rangle_\beta^2.\label{eq:diagonaloverlap}
\end{equation}
For the lower bound, we apply Jensen's inequality in the eigenbasis of $D$ to the expectation value in $\ket{v}$.

Since the boundary interaction is independent of Euclidean time, $\ket{\psi_\beta}$ is invariant under rotations of the circle. The generators $L_{\pm1}$ and $\bar L_{\pm1}$ carry nonzero spin and hence have vanishing expectation values in this state. Under the M\"obius map, $D$ transforms into $\lambda D$ plus a linear combination of these generators, so $\langle UDU^\dagger\rangle_\beta=\lambda\langle D\rangle_\beta$ [Eq.~\eqref{eq:mobiusenergy}]. With $H_{\rm bulk}(\beta)-E_{\rm vac}=(2\pi/\beta)D$, Eqs.~\eqref{eq:pantsnormbound} and~\eqref{eq:annulusjensen} give
\begin{equation}
 \log a_0(\beta)\geq-\mi(1/2)-\frac{\lambda\ell}{\pi}\,\beta(E_\beta-E_{\rm vac}),\label{eq:overlap}
\end{equation}
where $E_\beta\coloneqq\langle H_{\rm bulk}(\beta)\rangle_\beta$. For the annulus at $x=1/2$, $\lambda\ell<3.81$ (Sec.~\ref{sm:canonicalgeometry}).

\paragraph*{Entropy bound from the vacuum overlap---}In the long-strip limit, each boundary contributes a factor $z_B(\beta)$ to the closed-channel vacuum term. Since $a_0(\beta)>0$ by Eq.~\eqref{eq:annulusjensen}, projecting Eq.~\eqref{eq:normalizedstate} onto the vacuum gives $z_B(\beta)>0$. The free energy of one boundary is therefore $F_B(T)=-T\log z_B(\beta)$~\cite{FKgradient,FKinfrared}. Its negative temperature derivative can be shown to agree with the boundary entropy defined in Eq.~\eqref{eq:subtraction}~\cite{noteStripDerivative},
\begin{equation}
 s_B(T)=-F_B'(T)=(1-\beta\partial_\beta)\log z_B(\beta).\label{eq:s}
\end{equation}

We now use Eq.~\eqref{eq:overlap} to obtain a lower bound on $s_B(T)$. Since $z_B(\beta)$ is independent of the strip width $L$, we may take the derivative in Eq.~\eqref{eq:s} at fixed aspect ratio $u\coloneqq L/\beta$. Applying $1-\beta\,d/d\beta$ to the logarithm of Eq.~\eqref{eq:fraction} at fixed $u$ gives
\begin{multline}
 \beta\frac{d\log a_0}{d\beta}+s_B(T)=\log a_0+\tfrac12\left(1-\beta\tfrac{d}{d\beta}\right)\log Z-\tfrac{\pi u c}{12}\\
 =\tfrac12 S_{BB}(L,T)+\log a_0-\tfrac{\pi u c}{6}+\tfrac{u\beta}{2}(E_\beta-E_{\rm vac}).\label{eq:aspectidentity}
\end{multline}
The $E_\beta$ term comes from varying the strip width $L=u\beta$, since $(\partial_L\log Z)_\beta=-E_\beta$ by Eq.~\eqref{eq:strip}. The excitation energy enters with the opposite sign in Eq.~\eqref{eq:overlap}. Using that bound and $S_{BB}\geq0$, we obtain
\begin{align}
 &\beta\frac{d\log a_0}{d\beta}+s_B(1/\beta)+\mi(1/2)\nonumber\\
 &\quad\geq-\frac{\pi u c}{6}+\left(\frac{u}{2}-\frac{\lambda\ell}{\pi}\right)\beta(E_\beta-E_{\rm vac}).\label{eq:aspectenergy}
\end{align}

At $u=2\lambda\ell/\pi$, the excitation energy cancels in Eq.~\eqref{eq:aspectenergy}, leaving
\begin{equation}
 \frac{d\log a_0}{d\log\beta}\geq-s_B(1/\beta)-\mi(1/2)-\frac{\lambda\ell}{3}c.\label{eq:overlapslope}
\end{equation}
By the $g$-theorem~\cite{FKgradient}, the right-hand side is nondecreasing on cooling. If it were positive at any temperature, $\log a_0$ would grow at least linearly in $\log\beta$ on further cooling. The vacuum term would then exceed the full partition function, since $a_0^2$ is the vacuum fraction. For identical boundaries, all terms in the closed-channel sum are nonnegative, so the right-hand side of Eq.~\eqref{eq:overlapslope} must be nonpositive. Thus $s_B(1/\beta)\geq-\mi(1/2)-(\lambda\ell/3)c$, and $\lambda\ell<3.81$ gives Eq.~\eqref{eq:bound}. For a conformal boundary, the bound sharpens to $\log g_B\geq-\mi(1/2)-c$ (Sec.~\ref{sm:conformal}).

\paragraph*{Residual entropy and boundary heat capacity---}We next show that the boundary heat capacity $C_B(T)$ vanishes as $T\to0$. The remaining entropy loss $s_B(T)-s_B(0)=\int_0^T C_B(T')\,dT'/T'$ is the area under the heat capacity curve up to $T$ on a logarithmic temperature scale. Since this area tends to zero, peaks of fixed height at successively lower temperatures would have to become arbitrarily narrow in $\log T$. We rule this out by establishing a uniform bound on $|dC_B/d\log T|$, which sets a minimum width for peaks of a given height.

Equation~\eqref{eq:s} gives $C_B(T)=\beta^2\partial_\beta^2\log z_B$. To bound its slope, we need the second and third derivatives of $\log z_B$. The strip calculation in Sec.~\ref{sm:thermalapps} shows that these derivatives are $O(\beta^{-2})$ and $O(\beta^{-3})$, respectively, as $\beta\to\infty$. Applying $d/d\log T=-\beta\partial_\beta$ to $C_B(T)$ then gives, for some $K>0$ and all sufficiently small $T$,
\begin{equation}
 \left|\frac{d C_B(T)}{d\log T}\right|=\left|2\beta^2\partial_\beta^2\log z_B+\beta^3\partial_\beta^3\log z_B\right|\leq K.\label{eq:heatvariation}
\end{equation}
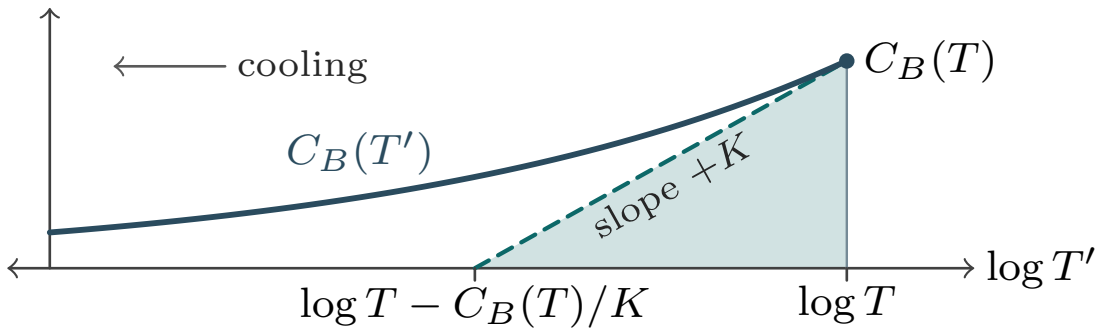
\begin{center}
\begin{tikzpicture}[x=1pt,y=1pt,line cap=round,line join=round,font=\footnotesize]
  \fill[replicaCutInk!19] (80,0) -- (150,39) -- (150,0) -- cycle;
  \draw[<->,black!75,line width=.5pt] (-8,0) -- (174,0);
  \draw[->,black!75,line width=.5pt] (0,0) -- (0,49);
  \draw[replicaInk!65,line width=.45pt] (150,0) -- (150,39);
  \draw[replicaCutInk,line width=.8pt,dash pattern=on 3pt off 2pt] (80,0) -- node[midway,sloped,below=1.5pt,inner sep=0pt,font=\scriptsize,text=black!85] {slope $+K$} (150,39);
  \draw[replicaInk,line width=1.1pt] plot[domain=0:150,samples=50,variable=\t] (\t,{39*exp(.82*(\t-150)/70)});
  \fill[replicaInk] (150,39) circle[radius=1.45pt];
  \node[right=3pt,inner sep=0pt] at (150,39) {$C_B(T)$};
  \node[above left,inner sep=1.5pt,text=replicaInk] at (74,16) {$C_B(T')$};
  \draw[<-,black!65,line width=.5pt] (12,38) -- (33,38) node[right=2pt,inner sep=0pt,font=\scriptsize,text=black!85] {cooling};
  \draw[black!75,line width=.5pt] (80,0) -- (80,-2.3) (150,0) -- (150,-2.3);
  \node[below=3pt,inner sep=0pt] at (80,0) {$\log T-C_B(T)/K$};
  \node[below=3pt,inner sep=0pt] at (150,0) {$\log T$};
  \node[right=2pt,inner sep=0pt] at (174,0) {$\log T'$};
\end{tikzpicture}
\end{center}
On cooling from $T$, Eq.~\eqref{eq:heatvariation} keeps the heat capacity above the dashed line of slope $K$. Since $C_B$ is nonnegative, the remaining entropy loss is at least the area $C_B(T)^2/(2K)$ of the shaded triangle. Thus
\begin{equation}
 C_B(T)^2\leq2K\,[s_B(T)-s_B(0)]\longrightarrow0\qquad(T\to0).\label{eq:heatlimit}
\end{equation}
Friedan and Konechny obtained this limit assuming that bulk conformal invariance is restored far from the boundary at $T=0$~\cite{FKinfrared}.

\paragraph*{Sharpness in the symmetric orbifold---}To test whether the coefficient of $-\mi(1/2)$ in Eq.~\eqref{eq:bound} is optimal, consider the symmetric orbifold of $N$ Ising models with a free boundary in each copy. The free boundary has $g=1$, so the orbifold projection gives the ultraviolet (UV) value $g_{\rm UV}=1/\sqrt{N!}$ for the free orbifold boundary labeled by the trivial representation of $S_N$~\cite{BBS}. Its UV boundary entropy is $s_{\rm UV}\coloneqq\log g_{\rm UV}=-\tfrac12\log(N!)$. The central charge grows linearly, $c=N/2$. It therefore suffices to show that $\mi(1/2)$ agrees with $-s_{\rm UV}$ to leading order at large $N$.

For $N$ independent Ising copies, the R\'enyi mutual information is $N$ times its single-copy value. In the orbifold, the path integral also sums over permutations of the copies around the cycles of the replica surface~\cite{Bantay}. For two disjoint intervals, this surface is a torus for two replicas and has genus two for three. In Sec.~\ref{sm:covers}, we compare the normalized replica partition functions of the orbifold and the independent copies on each surface and obtain

\newcommand{\orbifoldReplicaSurface}[1]{\vcenter{\hbox{\begin{tikzpicture}[x=1pt,y=1pt,line cap=round,line join=round]
  \tikzset{surface/.style={draw=replicaInk,line width=.6pt,top color=replicaHalfFill!55!white,bottom color=replicaInk!32!replicaHalfFill}}
  \ifnum#1=1
    \path[surface] (0,0) ellipse [x radius=10.2pt,y radius=6.1pt];
    \def\handlecenters{0}%
  \else
    \path[surface] (-15.7,0) .. controls (-15.7,5.1) and (-10.5,7.2) .. (-5.5,6.2) .. controls (-2.4,5.4) and (2.4,5.4) .. (5.5,6.2) .. controls (10.5,7.2) and (15.7,5.1) .. (15.7,0) .. controls (15.7,-5.1) and (10.5,-7.2) .. (5.5,-6.2) .. controls (2.4,-5.4) and (-2.4,-5.4) .. (-5.5,-6.2) .. controls (-10.5,-7.2) and (-15.7,-5.1) .. cycle;
    \def\handlecenters{-7.2,7.2}%
  \fi
  \foreach \cx in \handlecenters {
    \begin{scope}[shift={(\cx,0)}]
      \path[draw=replicaInk,fill=replicaInk!23!replicaHalfFill,line width=.48pt] (0,.55) ellipse [x radius=4.25pt,y radius=2.35pt];
      \begin{scope}
        \clip (0,.55) ellipse [x radius=4.25pt,y radius=2.35pt];
        \path[draw=replicaInk!75,fill=white,line width=.32pt] (0,-.5) ellipse [x radius=4.5pt,y radius=2.25pt];
      \end{scope}
    \end{scope}
  }
\end{tikzpicture}}}}
\begingroup
\begin{equation}
 \begin{array}{@{}c@{\hspace{7pt}}l@{}}
  \orbifoldReplicaSurface{1} & I^{(2)}(1/2)\leq N I^{(2)}_{\rm Ising}(1/2)+\log p(N),\\[3pt]
  \orbifoldReplicaSurface{2} & \mi(1/2)\leq N I^{(3)}_{\rm Ising}(1/2)+\tfrac12\log[N!\,p(N)].
 \end{array}\label{eq:orbifoldcoverbound}
\end{equation}
\endgroup
Here $p(N)$ counts the integer partitions of $N$. Since $p(N)\leq 2^N$, the torus bound is only $O(N)$, too small to account for $-s_{\rm UV}$. The genus-two bound gives $\mi(1/2)\leq-s_{\rm UV}+O(N)$, while Eq.~\eqref{eq:bound} applied to the free orbifold boundary gives $\mi(1/2)\geq-s_{\rm UV}-1.27c$. Since $c=N/2$, these bounds imply
\begin{equation}
 \mi(1/2)=\tfrac12\log(N!)+O(N)\qquad(N\to\infty).\label{eq:orbifoldthird}
\end{equation}
The coefficient of $-\mi(1/2)$ in Eq.~\eqref{eq:bound} is therefore optimal.

By Eq.~\eqref{eq:orbifoldthird}, the UV entropy $s_{\rm UV}$ lies only $O(N)$ above the lower bound in Eq.~\eqref{eq:bound}. The entropy loss along any flow from this boundary is therefore at most $O(N)$, and the leading $-\tfrac12 N\log N$ term survives in $s_B(0)$. A common boundary magnetic field drives each Ising copy from the free boundary to a fixed boundary with $g=1/\sqrt{2}$~\cite{Chatterjee}. For the orbifold of this flow with the trivial representation, the factor $1/\sqrt{N!}$ cancels in the ratio of the UV and infrared values of $g$~\cite{BBS}, giving an entropy loss of $(N/2)\log 2$. The largest loss thus grows linearly with $N$,
\begin{equation}
 \frac{N}{2}\log 2\ \leq\ \sup_B\bigl[s_{\rm UV}-s_B(0)\bigr]\ \leq\ C N,\label{eq:orbloss}
\end{equation}
where the supremum runs over flows from this UV boundary and $C$ is independent of $N$.

\paragraph*{Discussion---}Folding an interface between $\mathcal C_1$ and $\mathcal C_2$ identifies the interface entropy $s_{\rm int}(T)$ with the boundary entropy of $\mathcal C_1\otimes\overline{\mathcal C}_2$, where the bar denotes parity conjugation~\cite{OshikawaAffleck}. By additivity of the central charge and the vacuum R\'enyi mutual information, Eq.~\eqref{eq:bound} gives
\begin{equation}
 s_{\rm int}(T)\geq-\sum_{i=1}^2\bigl[I_i^{(3)}(1/2)+1.27\,c_i\bigr].\label{eq:foldedimpurity}
\end{equation}
Thus, the same lower bound applies to the interface entropy.

For a fixed bulk CFT, the lower bound on $s_B(T)$ in Eq.~\eqref{eq:bound} holds along every boundary RG flow. To obtain a common lower bound for a family of bulk theories at fixed $c$, it suffices to bound $\mi(1/2)$ uniformly from above. One could seek this upper bound with the conformal bootstrap, since the mutual information is determined by a four-point function of replica twist fields.

Since the boundary entropy decreases on cooling by the $g$-theorem, the lower bound in Eq.~\eqref{eq:bound} guarantees that the entropy loss $s_B(T_0)-s_B(0)$ is finite for any fixed $T_0>0$. Whether every such boundary RG flow reaches a conformal fixed point in the infrared remains open~\cite{FKinfrared}.

\begin{acknowledgments}
\interlinepenalty=10000
\textit{Acknowledgments}---The author acknowledges support from the \mbox{INAMORI} Frontier Program at Kyushu University, JSPS \mbox{KAKENHI} Grant Number~\mbox{23K20046}, MEXT Supporting Pioneering Research through AI for 1,000 Discovery challenges Program (SPReAD) Japan Grant Number~\mbox{JPMXP1726262823}, and JST PRESTO Grant Number~\mbox{JPMJPR26A6}. ChatGPT (OpenAI, GPT-6.2 Astra) assisted in developing the arguments and preparing the manuscript. The author is responsible for all content and conclusions.\par
\end{acknowledgments}

\flushbottom
\onecolumngrid
\clearpage
\setcounter{secnumdepth}{2}
\setcounter{section}{0}
\setcounter{figure}{0}
\renewcommand{\thefigure}{S\arabic{figure}}
\renewcommand{\theHfigure}{supplement.\arabic{figure}}
\setcounter{equation}{0}
\renewcommand{\thesection}{S\arabic{section}}
\renewcommand{\theequation}{S\arabic{equation}}
\renewcommand{\theHsection}{supplement.\arabic{section}}
\renewcommand{\theHequation}{supplement.\arabic{equation}}
\pdfbookmark[0]{Supplemental Material}{supplement}
\hypertarget{supplement-title}{}
\begin{center}
\ifdefined\standalonesupplement
{\large\bfseries Supplemental Material for\\ ``Can a Quantum Impurity Lose an Infinite Amount of Entropy upon Cooling?''\par}
\medskip
{Yuya Kusuki\par}
\smallskip
{\small\itshape
Institute for Advanced Study, Kyushu University, Fukuoka 819-0395, Japan\par
Department of Physics, Kyushu University, Fukuoka 819-0395, Japan\par
RIKEN Center for Interdisciplinary Theoretical and Mathematical Sciences (iTHEMS), Wako, Saitama 351-0198, Japan\par
JST, PRESTO, Kawaguchi, Saitama 332-0012, Japan\par}
\else
{\large\bfseries Supplemental Material\par}
\fi
\end{center}
\ifdefined\standalonesupplement
\pagenumbering{arabic}
\renewcommand{\thepage}{S\arabic{page}}
\fi

\section{Temperature derivatives on the strip}\label{sm:energy}

To bound $|dC_B/d\log T|$ in Eq.~\eqref{eq:heatvariation}, we need the derivatives of $\log z_B$ with respect to $\beta$ through third order. We first justify differentiating the long-strip limit at fixed temperature, then establish the uniform bounds needed as $T\to0$.

\subsection{Differentiating the long-strip limit}\label{sm:longstrip}

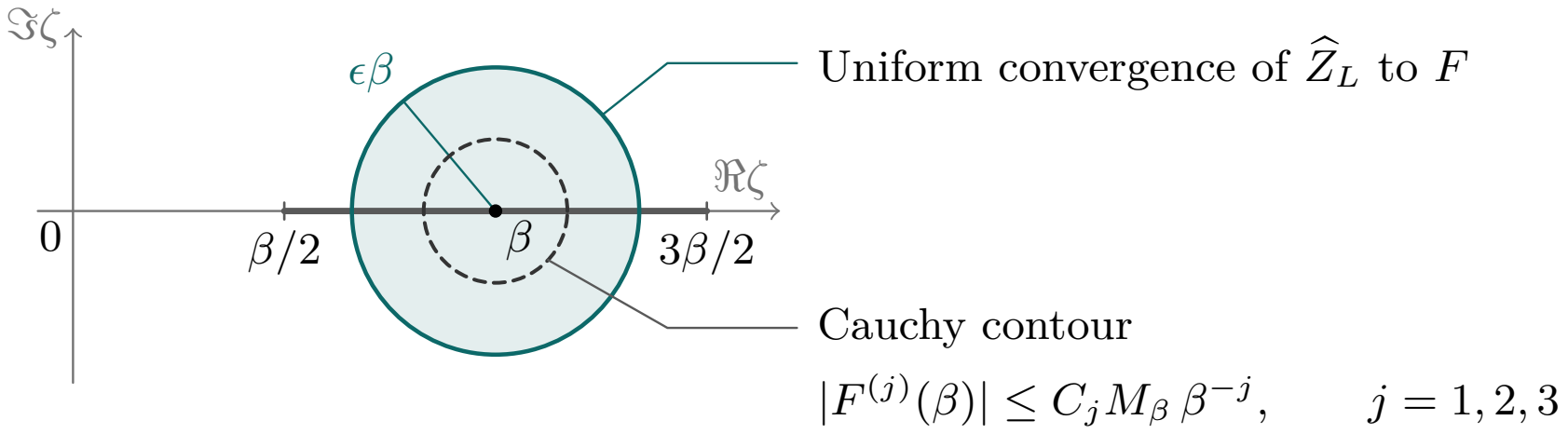
\begin{figure}[!b]
\centering
\begin{tikzpicture}[x=1cm,y=1cm,line cap=round,line join=round,font=\small]
 \coordinate (B) at (3,0);
 \fill[replicaCutInk!11] (B) circle[radius=1.02];
 \draw[->,black!55,line width=.45pt] (-.25,0)--(5.02,0) node[above left,inner sep=2pt] {$\Re\zeta$};
 \draw[->,black!55,line width=.45pt] (0,-1.22)--(0,1.30) node[left,inner sep=2pt] {$\Im\zeta$};
 \draw[black!65,line width=1.3pt] (1.50,0)--(4.50,0);
 \foreach \x/\lab in {1.5/{\beta/2},4.5/{3\beta/2}}{
   \draw[black!65,line width=.5pt] (\x,.06)--(\x,-.06) node[below,text=black,inner sep=2pt] {$\lab$};}
 \node[below left,inner sep=2pt] at (0,0) {$0$};
 \draw[replicaCutInk,line width=.85pt] (B) circle[radius=1.02];
 \draw[replicaCutInk,line width=.45pt] (B)--++(130:1.02) node[above left,inner sep=1.5pt] {$\epsilon\beta$};
 \draw[black!80,line width=.75pt,dash pattern=on 2.3pt off 1.7pt] (B) circle[radius=.51];
 \fill[black] (B) circle[radius=1.35pt];
 \node[below right,inner sep=1.8pt] at (B) {$\beta$};
 \draw[replicaCutInk,line width=.45pt] ([shift={(42:1.02)}]B)--(4.22,1.05)--(5.14,1.05);
 \node[anchor=west,inner sep=0pt] at (5.28,1.05) {Uniform convergence of $\widehat Z_L$ to $F$};
 \draw[black!65,line width=.45pt] ([shift={(-43:.51)}]B)--(4.22,-.83)--(5.14,-.83);
 \node[anchor=west,inner sep=0pt] at (5.28,-.83) {Cauchy contour};
 \node[anchor=west,inner sep=0pt] at (5.28,-1.34) {$|F^{(j)}(\beta)|\leq C_j M_\beta\,\beta^{-j},\qquad j=1,2,3$};
\end{tikzpicture}
\caption{Along the thick segment of the real axis, the normalized strip partition function approaches the vacuum contribution $F=z_B^2$ as $L\to\infty$. On the shaded disk, the convergence is uniform. Cauchy's integral formula on the dashed circle then implies convergence of the derivatives at $\beta$. With $|F|\leq C M_\beta$ on this circle of radius $\epsilon\beta/2$, we obtain the derivative bounds in Eq.~\eqref{eq:complexconvergence}.}
\label{fig:stripderivatives}
\end{figure}

For real inverse temperature $\beta>0$, the normalized strip partition function approaches the vacuum contribution $F(\beta)\coloneqq z_B(\beta)^2$ as $L\to\infty$. To derive Eq.~\eqref{eq:s} from the definition of the boundary entropy in Eq.~\eqref{eq:subtraction}, we must justify interchanging $\partial_\beta$ and the limit $L\to\infty$. At finite $L$, both the trace $Z(L,\zeta)=\tr e^{-\zeta H_{BB}(L)}$ in Eq.~\eqref{eq:strip} and the normalized partition function $\widehat Z_L(\zeta)\coloneqq e^{-\pi cL/(6\zeta)}Z(L,\zeta)$ are holomorphic for $\Re\zeta>0$. If $\widehat Z_L$ converges uniformly on a disk about $\beta$, Cauchy's integral formula on any smaller concentric circle guarantees convergence of the derivatives at $\beta$. At low temperature, we also need bounds on $\beta^j|F^{(j)}(\beta)|$ for $j=1,2,3$. Once we have extended $F$ holomorphically to the disk, Cauchy's estimate on any smaller circle $|\zeta-\beta|=r$ gives
\begin{equation}
 |F^{(j)}(\beta)|\leq\frac{j!}{r^j}\max_{|\zeta-\beta|=r}|F(\zeta)|.\label{eq:stripcauchy}
\end{equation}
We therefore seek a disk of radius $\epsilon\beta$ with $\epsilon>0$ independent of $\beta$ (Fig.~\ref{fig:stripderivatives}). With $r=\epsilon\beta/2$, it suffices to bound $|F|$ on the circle uniformly as $\beta\to\infty$.

For real $b\in[\beta/2,3\beta/2]$, we compare a strip of width $L$ with one of width $w\beta$, where $w\geq2$ is fixed and $L\geq w\beta$. In the closed channel, the contribution of an excited state of dimension $\Delta$ acquires a factor $e^{-2\pi(L-w\beta)\Delta/b}$ when we increase the width from $w\beta$ to $L$. Let $\Delta_1$ be the scaling dimension of the lightest non-vacuum bulk operator. For identical boundaries, all contributions are nonnegative. We therefore obtain
\begin{equation}
 0\leq\widehat Z_L(b)-F(b)\leq e^{-2\pi(L-w\beta)\Delta_1/b}\bigl[\widehat Z_{w\beta}(b)-F(b)\bigr].\label{eq:analyticstrip}
\end{equation}
Equation~\eqref{eq:analyticstrip} tells us how fast $\widehat Z_L$ approaches $F$ on the real axis. We cannot yet estimate $\widehat Z_L(\zeta)-F(\zeta)$ off the real axis, since we have only defined $F$ for real inverse temperatures. The uniform Cauchy criterion allows us to compare two strips of finite width instead. It suffices to show that $D(\zeta)\coloneqq\widehat Z_{L'}(\zeta)-\widehat Z_L(\zeta)$ tends to zero uniformly on a disk about $\beta$ as $L,L'\to\infty$. For $L'\geq L\geq w\beta$, the excited-state contributions decrease with width and the vacuum terms cancel, so $|D(b)|\leq\widehat Z_L(b)-F(b)$ on the real interval.

\needspace{5\baselineskip}
To control $D$ off the real axis, we apply the maximum principle separately in the upper and lower halves of the disk $|\zeta-\beta|<\beta/2$. We thus need a bound on $|D|$ along the semicircular arcs as well. For $b=\Re\zeta$, the triangle inequality applied to the sum over eigenstates of $H_{BB}(L)$ gives $|Z(L,\zeta)|\leq Z(L,b)$. Once we include the normalization factor, we obtain
\begin{equation}
 |\widehat Z_L(\zeta)|\leq\widehat Z_L(\Re\zeta)\exp\!\left[\frac{\pi cL}{6}\left(\frac{1}{\Re\zeta}-\Re\frac{1}{\zeta}\right)\right].\label{eq:complexstrip}
\end{equation}
Let $M_\beta\coloneqq\max_{\beta/2\leq b\leq3\beta/2}\widehat Z_{w\beta}(b)$. Throughout this interval, $\widehat Z_L(b)\leq M_\beta$ for $L\geq w\beta$. On the arcs, $\Re\zeta\geq\beta/2$, and Eq.~\eqref{eq:complexstrip} gives $|\widehat Z_L(\zeta)|\leq M_\beta e^{\pi cL/(3\beta)}$. We first consider $0\leq L'-L\leq\beta$. On the arcs, the same bound then holds for $|\widehat Z_{L'}(\zeta)|$ with an extra factor of at most $e^{\pi c/3}$. Together with Eq.~\eqref{eq:analyticstrip} on the diameter, these estimates give
\begin{equation}
 |D(\zeta)|\leq C M_\beta
 \begin{cases}
 e^{-\delta L/\beta}, & \zeta\in[\beta/2,3\beta/2],\\
 e^{A L/\beta}, & |\zeta-\beta|=\beta/2,
 \end{cases}\label{eq:stripdifference}
\end{equation}
with $C,A,\delta>0$ independent of $\beta$, $L$, and $L'$ at fixed $w$.

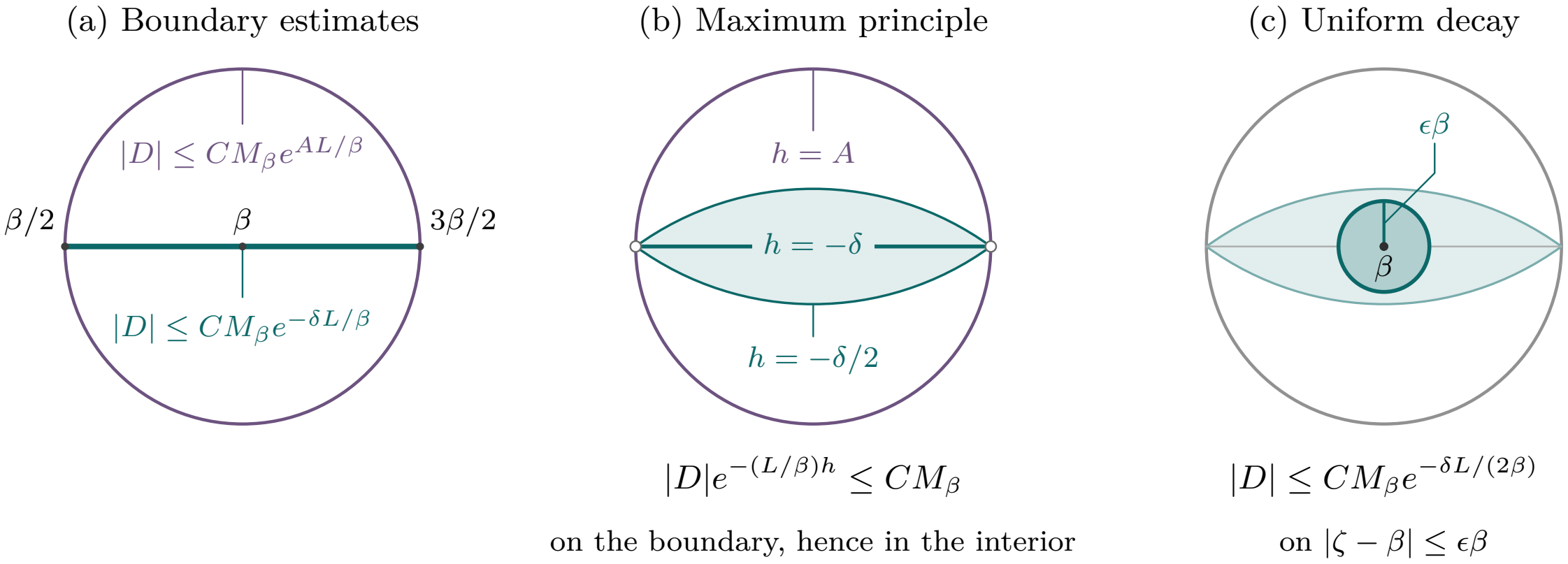
\begin{figure}[!b]
\centering
\begin{tikzpicture}[x=1cm,y=1cm,font=\small,line cap=round,line join=round]
 \definecolor{arcink}{RGB}{109,83,128}
 \def\R{1.68}
 \pgfmathsetmacro{\levelradius}{\R/sin(36)}
 \def\upperlevel{(-\R,0) arc[start angle=126,end angle=54,radius=\levelradius]}
 \def\lowerlevel{(\R,0) arc[start angle=-54,end angle=-126,radius=\levelradius]}
 \def\lensfill{\path[fill=replicaCutInk!12] \upperlevel arc[start angle=-54,end angle=-126,radius=\levelradius] -- cycle;}
 \def\levels{\draw[replicaCutInk,line width=.65pt] \upperlevel;\draw[replicaCutInk,line width=.65pt] \lowerlevel;}
 \tikzset{panel/.style={font=\small,anchor=base,inner sep=0pt,text height=1.6ex,text depth=.35ex},note/.style={font=\footnotesize,inner sep=1pt},ticklabel/.style={note,anchor=base,inner sep=0pt},result/.style={anchor=base,inner sep=0pt},resultnote/.style={note,anchor=base,inner sep=0pt},rim/.style={line width=.85pt},leader/.style={line width=.45pt}}
 \begin{scope}
  \node[panel] at (0,2.04) {(a) Boundary estimates};
  \draw[arcink,rim] (0,0) circle[radius=\R];
  \draw[replicaCutInk,line width=1.5pt] (-\R,0)--(\R,0);
  \node[note,anchor=base,text=arcink] (arcA) at (0,.79) {$|D|\leq C M_\beta e^{A L/\beta}$};
  \draw[arcink,leader] (0,\R)--([yshift=2pt]arcA.north);
  \node[note,anchor=base,text=replicaCutInk] (diamA) at (0,-.85) {$|D|\leq C M_\beta e^{-\delta L/\beta}$};
  \draw[replicaCutInk,leader] (0,0)--([yshift=2pt]diamA.north);
  \foreach \x in {-\R,0,\R}{\fill[black!76] (\x,0) circle[radius=1.05pt];}
  \node[ticklabel] at (0,.16) {$\beta$};
  \node[ticklabel,anchor=base east,xshift=-2.5pt] at (-\R,.16) {$\beta/2$};
  \node[ticklabel,anchor=base west,xshift=2.5pt] at (\R,.16) {$3\beta/2$};
 \end{scope}
 \begin{scope}[xshift=5.4cm]
  \node[panel] at (0,2.04) {(b) Maximum principle};
  \lensfill
  \draw[arcink,rim] (0,0) circle[radius=\R];
  \levels
  \draw[replicaCutInk,line width=1.05pt] (-\R,0)--(\R,0);
  \node[note,anchor=mid,fill=replicaCutInk!12,inner xsep=3pt,text=replicaCutInk] at (0,0) {$h=-\delta$};
  \node[note,anchor=base,text=arcink] (arcB) at (0,.79) {$h=A$};
  \draw[arcink,leader] (0,\R)--([yshift=2pt]arcB.north);
  \node[note,anchor=base,text=replicaCutInk] (levelB) at (0,-1.14) {$h=-\delta/2$};
  \draw[replicaCutInk,leader] (0,{-\R*tan(18)})--([yshift=1pt]levelB.north);
  \foreach \x in {-\R,\R}{\draw[black!58,fill=white,line width=.45pt] (\x,0) circle[radius=1.45pt];}
  \node[result] at (0,-2.29) {$\displaystyle |D|e^{-(L/\beta)h}\leq C M_\beta$};
  \node[resultnote] at (0,-2.88) {on the boundary, hence in the interior};
 \end{scope}
 \begin{scope}[xshift=10.8cm]
  \node[panel] at (0,2.04) {(c) Uniform decay};
  \lensfill
  \draw[black!43,rim] (0,0) circle[radius=\R];
  \draw[replicaCutInk!55,line width=.6pt] \upperlevel;
  \draw[replicaCutInk!55,line width=.6pt] \lowerlevel;
  \draw[black!32,line width=.45pt] (-\R,0)--(\R,0);
  \filldraw[fill=replicaCutInk!32,draw=replicaCutInk,line width=1.05pt] (0,0) circle[radius=.43];
  \draw[replicaCutInk,line width=.8pt] (0,0)--(0,.43) coordinate[midway] (radiusMid);
  \draw[replicaCutInk,leader] (radiusMid)--++(.48,.48)--++(0,.28) node[note,above,text=replicaCutInk] {$\epsilon\beta$};
  \fill[black!82] (0,0) circle[radius=1.2pt];
  \node[note,anchor=north,inner sep=.3pt] at (0,-.065) {$\beta$};
  \node[result] at (0,-2.29) {$\displaystyle |D|\leq C M_\beta e^{-\delta L/(2\beta)}$};
  \node[resultnote] at (0,-2.88) {on $|\zeta-\beta|\leq\epsilon\beta$};
 \end{scope}
\end{tikzpicture}
\caption{(a) The bound on $|D|$ decays exponentially on the diameter but allows exponential growth on the arcs. (b) The factor $e^{-(L/\beta)h}$ cancels both exponentials in (a). The maximum modulus principle extends the resulting bound to the interior. (c) The curves $h=-\delta/2$ enclose the lightly shaded region, where $|D|$ decays at least as fast as $e^{-\delta L/(2\beta)}$. The dark disk of radius $\epsilon\beta$ lies inside this region.}
\label{fig:stripmaximum}
\end{figure}

We now show that the decay on the diameter persists near its midpoint despite the growth allowed on the semicircles (Fig.~\ref{fig:stripmaximum}). More precisely, we claim that there exists an $\epsilon>0$ independent of $\beta$ such that
\begin{equation}
 |D(\zeta)|\leq C M_\beta e^{-\delta L/(2\beta)},\qquad |\zeta-\beta|\leq\epsilon\beta.\label{eq:stripinteriordecay}
\end{equation}
To prove this bound, we interpolate between the two exponents in Eq.~\eqref{eq:stripdifference}. In each half-disk, let $h$ be the bounded harmonic function with boundary values
\begin{equation}
 h(\zeta)=\begin{cases}
 -\delta, & \zeta\in(\beta/2,3\beta/2),\\
 A, & |\zeta-\beta|=\beta/2,\quad\Im\zeta\ne0.
 \end{cases}\label{eq:stripboundarydata}
\end{equation}
With this choice of $h$, Eq.~\eqref{eq:stripdifference} gives $|D|e^{-(L/\beta)h}\leq C M_\beta$ on both the diameter and the arc. As $\zeta$ approaches either endpoint from within the half-disk, the upper limit of $|D|e^{-(L/\beta)h}$ is at most $C M_\beta$, since $h\geq-\delta$ and $D$ is continuous. Since each half-disk is simply connected, $h$ is the real part of a holomorphic function. Thus $|D|e^{-(L/\beta)h}$ is the modulus of a holomorphic function, and the maximum modulus principle gives
\begin{equation}
 |D(\zeta)|\leq C M_\beta e^{(L/\beta)h(\zeta)}.\label{eq:stripmaximum}
\end{equation}
Since $h(\beta)=-\delta$, continuity gives $h\leq-\delta/2$ near the midpoint of the diameter. In the coordinate $(\zeta-\beta)/\beta$, neither the half-disks nor the boundary values depend on $\beta$. We may therefore choose $\epsilon>0$ independent of $\beta$ such that $h\leq-\delta/2$ for $|\zeta-\beta|\leq\epsilon\beta$. Equation~\eqref{eq:stripmaximum} then gives Eq.~\eqref{eq:stripinteriordecay}.

For the Cauchy criterion, we need to compare strips of arbitrary widths $L'>L\geq w\beta$. We extend the strip from $L$ to $L'$ in steps of length $\beta$, with a shorter last step if necessary. Since the bound in Eq.~\eqref{eq:stripinteriordecay} decreases by a factor $e^{-\delta/2}$ at each step, we obtain
\begin{equation}
 \sup_{|\zeta-\beta|\leq\epsilon\beta}\bigl|\widehat Z_{L'}(\zeta)-\widehat Z_L(\zeta)\bigr|
 \leq C M_\beta\sum_{k=0}^{\infty} e^{-\delta(L+k\beta)/(2\beta)}
 =\frac{C M_\beta}{1-e^{-\delta/2}}\,e^{-\delta L/(2\beta)}.\label{eq:stripwidthsum}
\end{equation}
At fixed $\beta$, the right-hand side tends to zero as $L\to\infty$, independently of $L'$. Thus $\widehat Z_L$ is uniformly Cauchy in $\zeta$ on this disk and converges uniformly to a function $G$. On the real diameter, Eq.~\eqref{eq:analyticstrip} identifies $G$ with $F$. As a uniform limit of holomorphic functions, $G$ is holomorphic in the interior of the disk. We write $F$ for this holomorphic extension.

The same comparison gives a bound on $|F|$. At the reference width $w\beta$, Eq.~\eqref{eq:complexstrip} gives $|\widehat Z_{w\beta}|\leq e^{\pi c w/3}M_\beta$. Setting $L=w\beta$ and taking $L'\to\infty$ in Eq.~\eqref{eq:stripwidthsum}, we find $|F|\leq C M_\beta$ throughout the disk. On the circle $|\zeta-\beta|=\epsilon\beta/2$, uniform convergence allows us to take the limit under the integral in Cauchy's formula for the derivatives. For $j=1,2,3$, the integral formula and Cauchy's estimate~\eqref{eq:stripcauchy} on this circle give
\begin{equation}
 \lim_{L\to\infty}\widehat Z_L^{(j)}(\beta)=F^{(j)}(\beta),\qquad \beta^j\big|F^{(j)}(\beta)\big|\leq C_j M_\beta,\label{eq:complexconvergence}
\end{equation}
where the constants $C_j$ are independent of $\beta$. Since $F(\beta)>0$, the case $j=1$ implies $\partial_\beta\log\widehat Z_L(\beta)\to\partial_\beta\log F(\beta)$. With $F=z_B^2$, this shows that the two expressions for $s_B$ in Eqs.~\eqref{eq:subtraction} and~\eqref{eq:s} agree.

\subsection{Uniform bounds at low temperature}\label{sm:thermalapps}

Since $s_B=-F_B'$ has a finite limit as $T\to0$, the boundary free energy also has a finite limit. We choose the zero of the boundary energy so that $F_B(0)=0$, which leaves $s_B$ and $C_B$ unchanged. To make the bounds in Eq.~\eqref{eq:complexconvergence} uniform at low temperature, we need to show that $M_\beta$ stays bounded as $\beta\to\infty$. The aspect ratio $w\beta/b$ varies over the interval in the definition of $M_\beta$. We can work at a single aspect ratio $u$ because $\widehat Z_L(b)$ decreases with $L$ at fixed $b$. For $w\geq\max\{2,3u/2\}$, we have $ub\leq w\beta$ throughout the interval and hence
\begin{equation}
 M_\beta=\max_{\beta/2\leq b\leq3\beta/2}\widehat Z_{w\beta}(b)\leq\max_{\beta/2\leq b\leq3\beta/2}\widehat Z_{ub}(b).\label{eq:fixedaspectmaximum}
\end{equation}

Since $b\geq\beta/2$, it suffices to bound $f(\beta)\coloneqq\log\widehat Z_{u\beta}(\beta)$ from above for large $\beta$. By Eq.~\eqref{eq:fraction}, $f=2\log(z_B/a_0)$. If we apply Eq.~\eqref{eq:overlap} directly to $\log a_0$, the resulting bound still depends on the bulk excitation energy. We can eliminate this energy by estimating the derivative of $\beta f$ at a suitable aspect ratio. For $u=4\lambda\ell/\pi$, Eqs.~\eqref{eq:s} and~\eqref{eq:aspectidentity} give
\begin{equation}
 \begin{aligned}
  \frac{d}{d\beta}(\beta f)&=4\log z_B+\frac{\pi cu}{3}-S_{BB}(u\beta,T)-4\left[\log a_0+\frac{u}{4}\,\beta(E_\beta-E_{\rm vac})\right]\\
  &\leq 4\log z_B+4\mi(1/2)+\frac{\pi cu}{3}.
 \end{aligned}\label{eq:overlapderivative}
\end{equation}
Here $u/4=\lambda\ell/\pi$, so the expression in brackets is precisely the combination that Eq.~\eqref{eq:overlap} bounds from below by $-\mi(1/2)$. The inequality then follows from $S_{BB}\geq0$.

To bound the remaining term $\log z_B$, we integrate $s_B=-F_B'$ from zero to $T$. With $F_B(0)=0$, we find
\begin{equation}
 \log z_B(1/T)=\frac{1}{T}\int_0^T s_B(T')\,dT'\;\longrightarrow\;s_B(0)\qquad(T\to0).\label{eq:residualentropyaverage}
\end{equation}
For sufficiently large $\beta_0$, the right-hand side of Eq.~\eqref{eq:overlapderivative} is therefore bounded above by a constant $C$ on $[\beta_0,\infty)$. Integration from $\beta_0$ to $\beta$ gives
\begin{equation}
 f(\beta)\leq\frac{\beta_0}{\beta}f(\beta_0)+\left(1-\frac{\beta_0}{\beta}\right)C.\label{eq:integratedstripbound}
\end{equation}
By Eq.~\eqref{eq:fixedaspectmaximum}, this upper bound on $f$ implies $M_\beta=O(1)$. Equation~\eqref{eq:complexconvergence} then gives $\partial_\beta^j F=O(\beta^{-j})$ for $j=1,2,3$. Since $F=z_B^2\to e^{2s_B(0)}>0$ by Eq.~\eqref{eq:residualentropyaverage}, the same estimates hold for the derivatives of $\log z_B=\tfrac12\log F$. The bounds for $j=2,3$ therefore give the desired uniform bound on $|dC_B/d\log T|$ in Eq.~\eqref{eq:heatvariation}.

\subsection{Sharper entropy bound for conformal boundaries}\label{sm:conformal}

For a general boundary, we chose $u=2\lambda\ell/\pi$ in Eq.~\eqref{eq:aspectenergy} to cancel the bulk excitation energy. For a conformal boundary, we can bound this energy directly from the open-channel spectrum and obtain a stronger result at $L=\beta$. At fixed $u$, scale invariance makes $a_0$ independent of $\beta$, so the left-hand side of Eq.~\eqref{eq:aspectenergy} reduces to $\log g_B+\mi(1/2)$.

At $u=1$, the excitation energy can lower the right-hand side of Eq.~\eqref{eq:aspectenergy} by at most $(3.81/\pi-1/2)\beta(E_\beta-E_{\rm vac})$, since $\lambda\ell<3.81$ and $E_\beta\geq E_{\rm vac}$. To bound this contribution, we evaluate $E_\beta=-(\partial_L\log Z)_\beta$ using $H_{BB}(L)=(\pi/L)(L_0-c/24)$ in Eq.~\eqref{eq:strip}. At $L=\beta$, we find $\beta(E_\beta-E_{\rm vac})=\pi(5c/24-\langle L_0\rangle_{\rm open})$, where $\langle L_0\rangle_{\rm open}$ is the thermal average on the strip. Since $L_0\geq0$ by unitarity, $\beta(E_\beta-E_{\rm vac})\leq5\pi c/24$. We therefore obtain
\begin{equation}
 \log g_B\geq-\mi(1/2)-\left(\frac{\pi}{16}+\frac{5(3.81)}{24}\right)c\geq-\mi(1/2)-c.\label{eq:conformalbound}
\end{equation}

\section{Sewing the replica pair of pants}\label{sm:replica}

We now derive the lower bound on the vacuum overlap,
\begin{equation*}
 \log a_0(\beta)\geq-\mi(1/2)-\frac{\lambda\ell}{\pi}\,\beta(E_\beta-E_{\rm vac}).\tag{\ref{eq:overlap}}
\end{equation*}
In view of the Cauchy--Schwarz inequality~\eqref{eq:cs}, it suffices to find an upper bound on $\norm{P}_{\rm HS}$ and a lower bound on $|\bra{\psi_\beta}P(\vac,v)|$ for a suitable unit state $v$. The first requires a comparison of the vacuum normalizations in the replica and round coordinates. For the second, we fill the upper hole with the vacuum and relate the resulting annulus amplitude to the bulk excitation energy.

\subsection{Vacuum normalization}\label{sm:vacnorm}

\pgfmathdeclarefunction{repR}{2}{\pgfmathparse{(3+2*sqrt(2)*cos(#2))^(1/(2*#1))}}
\pgfmathdeclarefunction{repLong}{3}{\pgfmathparse{(atan2(sin(#3),sqrt(2)+cos(#3))+360*#2)/#1-55}}
\pgfmathdeclarefunction{repRimX}{2}{\pgfmathparse{2*#1*sin(#2)/(1+#1*#1)}}
\pgfmathdeclarefunction{repRimY}{2}{\pgfmathparse{((1-#1*#1)*cos(25)-2*#1*cos(#2)*sin(25))/(1+#1*#1)}}
\newcommand{\replicaRim}[4]{plot[domain=#3:#4,samples=43,variable=\a] ({repRimX(repR(#1,\a),repLong(#1,#2,\a))},{repRimY(repR(#1,\a),repLong(#1,#2,\a))})}
\pgfdeclareradialshading{replicaSphereTone}{\pgfpoint{-7bp}{8bp}}{color(0bp)=(replicaHalfFill!33!white); color(15bp)=(replicaHalfFill!70!white); color(23bp)=(replicaHalfFill); color(30bp)=(replicaInk!29!replicaHalfFill); color(50bp)=(replicaInk!40!replicaHalfFill)}
\def\replicaTilt{0.4226}
\tikzset{s6 equator/.style={draw=replicaInk!75,line width=.43pt},s6 hidden/.style={dash pattern=on 1.15pt off 1.15pt},s6 rim/.style={draw=replicaCutInk,line width=1.05pt},s6 other rim/.style={draw=replicaRimInk,line width=.65pt},s6 globe/.style={x=34pt,y=34pt,baseline=-.5ex,line cap=round,line join=round}}
\newcommand{\replicaPoles}{%
  \fill[replicaInk] (0,0.9063) circle[radius=.95pt] node[right,yshift=-1.9pt,inner sep=1.6pt,font=\scriptsize,text=replicaInk] {$0$};
  \draw[draw=replicaInk,fill=white,line width=.5pt] (0,-0.9063) circle[radius=.92pt] node[right,yshift=2.15pt,inner sep=1.6pt,font=\scriptsize,text=replicaInk] {$\infty$};}
\newcommand{\replicaQuarterMark}[2][]{\draw[draw=white,fill=replicaCutInk,line width=.38pt,#1] #2 circle[radius=1.37pt];}
\newcommand{\replicaBaseCap}{\tikz[s6 globe]{%
  \shade[shading=replicaSphereTone] (0,0) circle[radius=1];
  \draw[s6 equator] (-100:1 and \replicaTilt) arc[start angle=-100,end angle=0,x radius=1,y radius=\replicaTilt];
  \draw[s6 equator,s6 hidden,draw=replicaInk!56] (0:1 and \replicaTilt) arc[start angle=0,end angle=170,x radius=1,y radius=\replicaTilt];
  \path[fill=white] \replicaRim{1}{0}{341.2332}{570.7372} arc[start angle=162.3515,delta angle=68.2662,radius=1] -- cycle;
  \draw[replicaInk,line width=.62pt] (0:1) arc[start angle=0,end angle=162.3515,radius=1];
  \draw[replicaInk,line width=.62pt] (230.6177:1) arc[start angle=230.6177,end angle=360,radius=1];
  \draw[s6 rim,s6 hidden,line width=.8pt] \replicaRim{1}{0}{210.7372}{341.2332};
  \draw[s6 rim] \replicaRim{1}{0}{341.2332}{570.7372};
  \replicaQuarterMark{(-0.5792,-0.8123)}
  \replicaQuarterMark{(-0.2924,-0.7977)}
  \replicaQuarterMark{(-0.5792,0.4695)}
  \replicaQuarterMark[draw=replicaCutInk,fill=white,line width=.5pt]{(-0.866,-0.4515)}
  \replicaPoles}}
\newcommand{\replicaLiftedCaps}{\tikz[s6 globe]{%
  \shade[shading=replicaSphereTone] (0,0) circle[radius=1];
  \draw[s6 equator] (-130:1 and \replicaTilt) arc[start angle=-130,end angle=-40,x radius=1,y radius=\replicaTilt];
  \draw[s6 equator] (-10:1 and \replicaTilt) arc[start angle=-10,end angle=0,x radius=1,y radius=\replicaTilt];
  \draw[s6 equator,s6 hidden,draw=replicaInk!56] (0:1 and \replicaTilt) arc[start angle=0,end angle=80,x radius=1,y radius=\replicaTilt];
  \draw[s6 equator,s6 hidden,draw=replicaInk!56] (110:1 and \replicaTilt) arc[start angle=110,end angle=180,x radius=1,y radius=\replicaTilt];
  \draw[s6 equator] (180:1 and \replicaTilt) arc[start angle=180,end angle=200,x radius=1,y radius=\replicaTilt];
  \path[fill=white] \replicaRim{3}{0}{0}{360} -- cycle;
  \path[fill=white] \replicaRim{3}{1}{0}{360} -- cycle;
  \draw[replicaInk,line width=.62pt] (0:1) arc[start angle=0,end angle=360,radius=1];
  \draw[s6 rim] \replicaRim{3}{0}{0}{360};
  \draw[s6 other rim] \replicaRim{3}{1}{0}{360};
  \draw[s6 other rim,s6 hidden] \replicaRim{3}{2}{0}{360};
  \replicaQuarterMark{(-0.785,-0.4912)}
  \replicaQuarterMark{(-0.6738,-0.4669)}
  \replicaQuarterMark{(-0.785,0.0266)}
  \replicaQuarterMark{(-0.9036,-0.3282)}
  \replicaPoles}}
\newcommand{\replicaCircularCaps}{\tikz[x=1pt,y=1pt,baseline=-.5ex,scale=1.4,line cap=round]{%
  \replicaRoundBody
  \replicaRoundInput{8.3}{}\replicaRoundInput{-8.3}{}
  \foreach \a in {0,90,180,270}{\filldraw[fill=replicaCutInk,draw=white,line width=.3pt] (\a:16.6) circle[radius=1.05pt];}}}

The genus-two surfaces that give $e^{2\mi(1/2)}$ and $\norm{P}_{\rm HS}^2$ are conformally equivalent. To compare the vacuum normalizations, we must also consider the disks sewn to the three rims. Each disk is conformally equivalent to its counterpart, but in general we cannot choose the conformal maps on the disks and on the pair of pants to agree along all three rims. At $x=1/2$, we can place the twist and antitwist at $0$ and $\infty$ on the $w$-sphere and take $|w-\sqrt2|=1$ as the reflection circle in Eq.~\eqref{eq:sewingdiagram}. Since the disk inside this circle contains neither branch point, it lifts under $w=t^3$ to three disjoint disks $D_{j,\mathrm{rep}}$ on the single-interval replica sphere. Each has local coordinate $\xi\coloneqq w-\sqrt2$. Their complement is the replica pair of pants $\Omega_{\rm rep}$. By circular uniformization~\cite{Henrici}, we can map $\Omega_{\rm rep}$ conformally to the complement $\Omega_\circ$ of three round disks $D_{j,\circ}$.
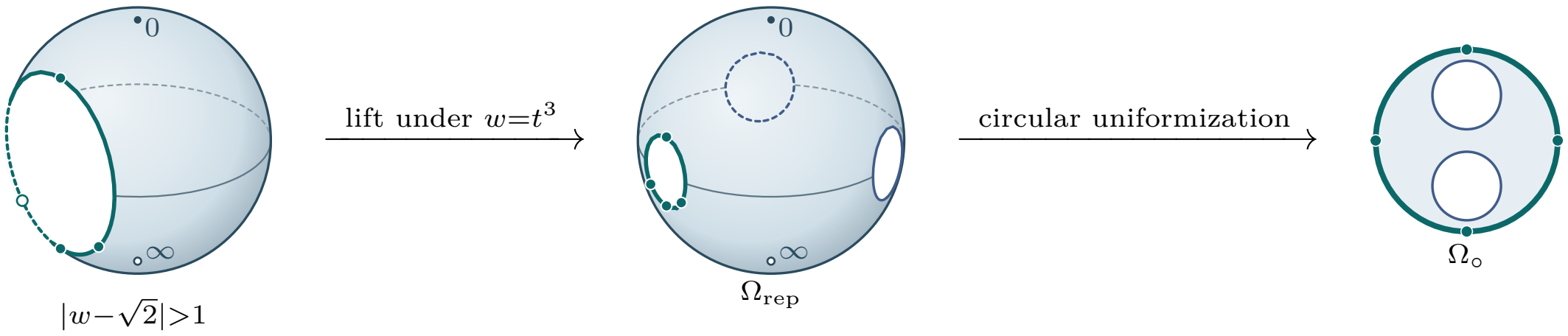
\begin{equation}
 \underset{|w-\sqrt2|>1}{\replicaBaseCap}
 \quad\xrightarrow{\ \text{lift under }w=t^3\ }\quad
 \underset{\Omega_{\rm rep}}{\replicaLiftedCaps}
 \quad\xrightarrow{\ \text{circular uniformization}\ }\quad
 \underset{\Omega_\circ}{\replicaCircularCaps}
 \label{eq:capdomains}
\end{equation}
The four marks in the left panel of Eq.~\eqref{eq:capdomains} indicate $\xi=1,i,-1,-i$. The middle panel shows their lifts to the rim surrounding $t=1$, with dashed curves and open dots on the back of the sphere. In the right panel, this rim becomes the outer circle of the disk, and the other two rims bound the upper and lower holes in Eq.~\eqref{eq:pstate}. We mark four equally spaced points on the outer circle. These marks need not coincide with the images of the four points in the middle panel.

To keep track of the vacuum amplitudes, we use the double $\widehat M$ of a surface $M$ with boundary. We obtain it by sewing $M$ to its mirror $\overline M$ along their common boundary, as shown here for a pair of pants $\Omega$.
\begingroup
\newcommand{\doubleHalf}[2]{\vcenter
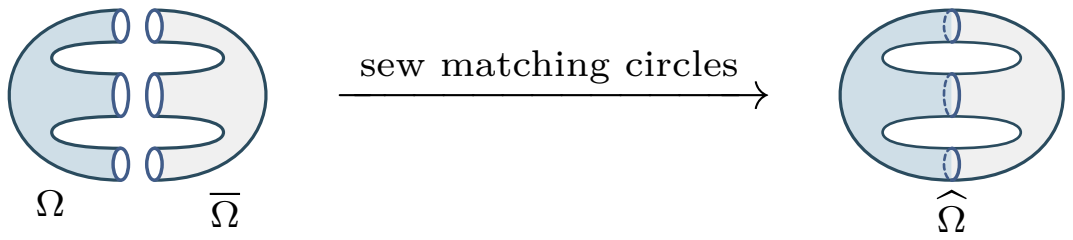
{\hbox{\begin{tikzpicture}[x=1pt,y=1pt,xscale=#1,line cap=round,line join=round]
  \filldraw[fill=#2,draw=replicaInk,line width=.6pt] \replicaSurfacePath;
  \foreach \y/\h in {-13/3,0/4,13/3}{\draw[fill=white,draw=replicaRimInk,line width=.65pt] (0,\y) ellipse[x radius=1.45pt,y radius=\h pt];}
\end{tikzpicture}}}}
\begin{equation}
 \widehat M\coloneqq M\cup_{\partial M}\overline M,
 \qquad\qquad
 \underset{\Omega}{\doubleHalf{1}{replicaHalfFill}}\;
 \underset{\overline\Omega}{\doubleHalf{-1}{black!6}}
 \;\xrightarrow{\;\text{sew matching circles}\;}\;
 \underset{\widehat\Omega}{\vcenter{\hbox{\replicaDouble}}}.
 \label{eq:surfacedouble}
\end{equation}
\endgroup
We write $Z(\widehat M)$ for the bulk CFT partition function on the double with the metric of $M$ reflected across $\partial M$. For $\alpha\in\{\mathrm{rep},\circ\}$, the pair of pants $\Omega_\alpha$ prepares $\ket{\Omega_\alpha}$ and each disk $D_{j,\alpha}$ prepares $\bra{D_{j,\alpha}}$. Sewing the three disks to $\Omega_\alpha$ gives the sphere partition function. Sewing each disk to its mirror gives the squared norm of its state and fixes the normalization of the vacuum in the disk coordinate,
\begingroup
\newcommand{\sewnSphere}[1]{\vcenter{\hbox{\begin{tikzpicture}[x=1pt,y=1pt,line join=round]
  \colorlet{capFill}{replicaCutInk!28!white}
  \ifnum#1=3
    \draw[replicaInk,fill=replicaHalfFill,line width=.65pt] (0,0) circle[radius=12.4pt];
    \draw[replicaRimInk,fill=capFill,line width=.6pt,rotate=18] (-6,-3.3) ellipse[x radius=3pt,y radius=3.7pt];
    \draw[replicaRimInk,fill=capFill,line width=.6pt,rotate=-18] (6,-3.3) ellipse[x radius=3pt,y radius=3.7pt];
    \draw[replicaRimInk,fill=capFill,line width=.6pt] (0,6.6) ellipse[x radius=3.7pt,y radius=2.1pt];
  \else
    \path[fill=black!8] (0,0) circle[radius=12.4pt];
    \path[fill=capFill] (0,12.4) arc[start angle=90,end angle=270,radius=12.4pt] arc[start angle=-90,end angle=90,x radius=2.5pt,y radius=12.4pt] --cycle;
    \draw[replicaInk,line width=.65pt] (0,0) circle[radius=12.4pt];
    \draw[replicaRimInk,line width=.65pt] (0,12.4) arc[start angle=90,end angle=-90,x radius=2.5pt,y radius=12.4pt];
    \draw[replicaRimInk,line width=.5pt,dash pattern=on 1.2pt off .9pt] (0,12.4) arc[start angle=90,end angle=270,x radius=2.5pt,y radius=12.4pt];
  \fi
\end{tikzpicture}}}}
\begin{equation}
 \langle D_{1,\alpha},D_{2,\alpha},D_{3,\alpha}\vert\Omega_\alpha\rangle
 = Z\!\left(\sewnSphere{3}\right)\!=\!Z(\bb{S}^2),
 \quad
 \langle D_{j,\alpha}\vert D_{j,\alpha}\rangle
 = Z\!\left(\sewnSphere{1}\right)\!=\!Z(\widehat D_{j,\alpha}),
 \quad
 \bra{0}_{j,\alpha}\coloneqq\frac{\bra{D_{j,\alpha}}}{\sqrt{Z(\widehat D_{j,\alpha})}}.
 \label{eq:vacuumcaps}
\end{equation}
We write $\bra{0,0,0}$ for the tensor product of the three vacuum bras. For $\Omega_\circ$, dividing the map from the two holes to the outer rim by $\langle 0,0,0\vert\Omega_\circ\rangle$ gives $P$ in Eq.~\eqref{eq:pstate}, with $P(\vac,\vac)=\vac$. In either geometry, sewing the two halves with this normalization yields~\cite{Segal}

\begin{equation}
 \frac{Z\!\left(\vcenter{\hbox{\scalebox{.78}{\replicaDouble}}}\right)}{|\langle 0,0,0\vert\Omega_\alpha\rangle|^2}
 =\frac{Z(\widehat\Omega_\alpha)\prod_{j=1}^3 Z(\widehat D_{j,\alpha})}{|Z(\bb{S}^2)|^2}
 =\begin{cases}
 e^{2\mi(1/2)}, & \alpha=\mathrm{rep},\\[2pt]
 \norm{P}_{\rm HS}^2, & \alpha={\circ}.
 \end{cases}
 \label{eq:vacuumsewing}
\end{equation}
\endgroup

We first apply a M\"obius transformation to $\Omega_\circ$ so that $\partial\Omega_\circ$ and $\partial\Omega_{\rm rep}$ are disjoint. We use the same metric on the sphere for both geometries so that the factors $|Z(\bb{S}^2)|^2$ in Eq.~\eqref{eq:vacuumsewing} cancel in the ratio. Near each of the six boundary curves, we choose the cylindrical metric $ds^2=|dz|^2/|z|^2$, where $z$ is the local coordinate of the corresponding disk. To determine how $Z(\widehat M)$ depends on the metric, we compare its Weyl anomaly~\cite{FriedanShenker} with that of $d(M)\coloneqq\det_\zeta\Delta_M^{\rm D}$, the zeta-regularized determinant of the positive Dirichlet Laplacian on $M$~\cite{Alvarez}. The two halves of $\widehat M$ contribute equally to the Weyl variation of $\log Z(\widehat M)$. The boundary terms in the Polyakov--Alvarez formula vanish because $\partial M$ is geodesic and the Weyl factor is even under reflection across $\partial M$. Thus $\log Z(\widehat M)$ and $-c\log d(M)$ have the same Weyl variation. For this class of metrics, $Z(\widehat M)d(M)^c$ therefore depends only on the conformal type of $M$.

The two pairs of pants are conformally equivalent, as are $D_{j,\mathrm{rep}}$ and $D_{j,\circ}$ for each $j$. The factors $Z(\widehat M)d(M)^c$ thus cancel in the ratio, leaving only the determinants. With $\mathcal D(\Omega_\alpha)\coloneqq d(\Omega_\alpha)\prod_{j=1}^{3}d(D_{j,\alpha})$, we find
\begin{equation}
 2\bigl[\mi(1/2)-\log\norm{P}_{\rm HS}\bigr]
 =c\log\frac{\mathcal D(\Omega_\circ)}{\mathcal D(\Omega_{\rm rep})}
 =\frac{c}{12}I^{\rm L}(\Omega_{\rm rep}).
 \label{eq:seamanomaly}
\end{equation}
The last equality follows from Luo's determinant formula for the generalized Loewner energy~\cite[Theorem~A(c), Eq.~(1.2)]{Luo}. By part~(b) of the same theorem, this energy is nonnegative and vanishes precisely when all three boundary curves are circles. We thus recover Eq.~\eqref{eq:pantsnorm} and the norm bound~\eqref{eq:pantsnormbound}.

For the inequality alone, we can also use Koebe's iteration~\cite{Henrici}. At each step, we map the exterior of one disk conformally onto the exterior of a round disk. We fill the other two holes with the images of their vacuum disks under this map. The exterior of the round disk then prepares the vacuum bra on its boundary. In the new coordinate, the original disk prepares $V\ket{0}$, where $V$ is the unitary that implements the change of boundary coordinate~\cite{Segal}. The ratio of the original vacuum amplitude to the one with the round disk is therefore $\langle0|V|0\rangle$. The change of normalization multiplies the Hilbert--Schmidt norm by $|\langle0|V|0\rangle|\leq1$. In the limit, every finite sum of squared matrix elements for $\Omega_\circ$ is bounded by the original sewing sum in Eq.~\eqref{eq:sewingdiagram}. The supremum of these finite sums gives Eq.~\eqref{eq:pantsnormbound}.

\subsection{Reflection and the annulus map}\label{sm:reflection}

We now explain the reflection used in Eq.~\eqref{eq:cutgeometry}. On the replica sphere $w=t^3$, complex conjugation $t\mapsto\bar t$ preserves the disk containing $t=1$ and exchanges the other two. After uniformization, we take the rim of the invariant disk as the outer circle of $\Omega_\circ$. In the round geometry of Sec.~\ref{sm:canonicalgeometry}, the great circle fixed by the reflection passes through the center of this cap and its antipode. Stereographic projection from the cap center sends the antipode to the origin and the great circle to a line through it. The cut thus follows a diameter of the disk. Once we sew on the half-cylinder, both ends of the cut lie on $B$, and the inner product includes the boundary degrees of freedom there.

To evaluate $\langle UDU^\dagger\rangle_\beta$ in Eq.~\eqref{eq:annulusjensen}, we first put the annulus in Eq.~\eqref{eq:transferdiagram} into concentric form. The rim of the lower hole is the image of a circle $|z|=r$, with $0<r<1$, under a disk automorphism
\begin{equation}
 m(z)\coloneqq\frac{z+z_0}{1+\bar z_0z},\qquad |z_0|<1.\label{eq:diskautomorphism}
\end{equation}
The radial evolution time is $\ell\coloneqq-\log r$. As the diagram shows, we apply $m^{-1}$ only to the bulk annulus. The half-cylinder carrying $B$ enters through $\bra{\psi_\beta}$.
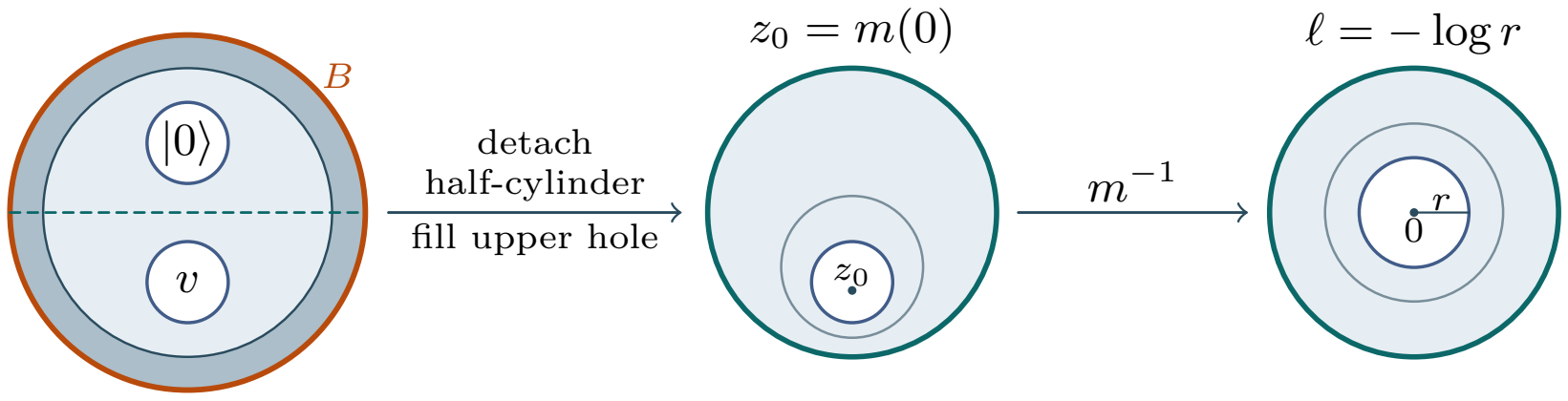
\begin{equation}
 \begin{tikzpicture}[baseline=(sNineAmplitude.base),x=10mm,y=10mm,line cap=round,line join=round,font=\small]
  \tikzset{outer rim/.style={draw=replicaCutInk,fill=replicaHalfFill!52!white,line width=1.05pt},inner rim/.style={draw=replicaRimInk,fill=white,line width=.65pt},time slice/.style={draw=replicaInk!63,line width=.48pt}}
  \def\offsetmod{.54}
  \def\innerR{.38}
  \pgfmathsetmacro{\midR}{sqrt(\innerR)}
  \tikzset{declare function={shiftedY(\s)=-\offsetmod*(1-\s*\s)/(1-\offsetmod*\offsetmod*\s*\s);shiftedR(\s)=\s*(1-\offsetmod*\offsetmod)/(1-\offsetmod*\offsetmod*\s*\s);}}
  \pgfmathsetmacro{\holeY}{shiftedY(\innerR)}
  \pgfmathsetmacro{\holeR}{shiftedR(\innerR)}
  \draw[physical B,fill=replicaHalfFill!78!replicaInk] (0,0) circle[radius=1.23];
  \draw[outer rim,draw=replicaInk,line width=.46pt] (0,0) circle[radius=1];
  \draw[draw=replicaCutInk,dash pattern=on 2pt off 1.5pt,line width=.52pt] (-1.23,0)--(1.23,0);
  \node[anchor=south west,inner sep=.6pt,text=physicalBInk,font=\scriptsize] at (43:1.23) {$B$};
  \draw[inner rim] (0,-\holeY) circle[radius=\holeR] node {$\vac$};
  \draw[inner rim] (0,\holeY) circle[radius=\holeR] node {$v$};
  \draw[->,replicaInk,line width=.55pt] (1.39,0)--(3.42,0) node[midway,above,inner sep=2pt,text=black,font=\scriptsize,align=center] {detach\\half-cylinder} node[midway,below,inner sep=2pt,text=black,font=\scriptsize] {fill upper hole};
  \begin{scope}[shift={(4.60,0)}]
   \node[above,inner sep=1.8pt,font=\small] at (0,1.03) {$z_0=m(0)$};
   \draw[outer rim] (0,0) circle[radius=1];
   \draw[time slice] (0,{shiftedY(\midR)}) circle[radius={shiftedR(\midR)}];
   \draw[inner rim] (0,\holeY) circle[radius=\holeR];
   \fill[replicaInk] (0,-\offsetmod) circle[radius=.85pt];
   \node[anchor=south,inner sep=.85pt,font=\scriptsize] at (0,-\offsetmod) {$z_0$};
  \end{scope}
  \draw[->,replicaInk,line width=.55pt] (5.75,0)--(7.34,0) node[midway,above,inner sep=2pt,text=black] {$m^{-1}$};
  \begin{scope}[shift={(8.49,0)}]
   \node[above,inner sep=1.8pt,font=\small] at (0,1.03) {$\ell=-\log r$};
   \draw[outer rim] (0,0) circle[radius=1];
   \draw[time slice] (0,0) circle[radius=\midR];
   \draw[inner rim] (0,0) circle[radius=\innerR];
   \draw[replicaInk,line width=.42pt] (0,0)--(\innerR,0) node[midway,above,inner sep=.35pt,text=black,font=\scriptsize] {$r$};
   \fill[replicaInk] (0,0) circle[radius=.85pt] node[below,inner sep=1pt,text=black,font=\scriptsize] {$0$};
  \end{scope}
  \begin{scope}[yshift=-1.63cm,every node/.style={anchor=base,inner sep=0pt,font=\normalsize}]
   \node (sNineAmplitude) at (0,0) {$\langle X_0|X_v\rangle$};
   \node at (2.405,0) {$=$};
   \node at (4.60,0) {$\bra{\psi_\beta}P(\vac,v)$};
   \node at (6.545,0) {$=$};
   \node at (8.49,0) {$\bra{\psi_\beta}Ue^{-\ell D}\ket{v}.$};
  \end{scope}
 \end{tikzpicture}\label{eq:suppannulusevolution}
\end{equation}
The gray circle in the middle panel is the image of $|z|=\sqrt r$ under $m$. Let $a$ and $R$ be the Euclidean center and radius of the lower hole. Both the affine map $f(\zeta)=a+R\zeta$ and $g(\zeta)=m(r\zeta)$ take the unit disk conformally onto this hole. The advantage of $g$ in Eq.~\eqref{eq:suppannulusevolution} is that $m^{-1}(g(\zeta))=r\zeta$, so radial evolution acts directly on $\ket{v}$. Since $f^{-1}\circ g$ is a M\"obius automorphism of the unit disk, the corresponding unitary preserves the vacuum. We choose the coordinate on the upper hole by reflection. Neither change of basis affects $\norm{P}_{\rm HS}$.

We can read off the action of $U$ on $L_0$ from the infinitesimal dilation $\delta z=\epsilon z$. In the coordinate $w=m(z)$, it induces $\delta w=\epsilon z\,m'(z)$. Since $L_n$ generates the vector field $w^{n+1}\partial_w$, the coefficients of $1,w,w^2$ in $z\,m'(z)$ multiply $L_{-1},L_0,L_1$, respectively. With $z=m^{-1}(w)=(w-z_0)/(1-\bar z_0w)$, we find
\begin{equation}
 \begin{aligned}
 z\,m'(z)&=\frac{(w-z_0)(1-\bar z_0w)}{1-|z_0|^2},\\
 UL_0U^\dagger&=\frac{-z_0L_{-1}+(1+|z_0|^2)L_0-\bar z_0L_1}{1-|z_0|^2}.
 \end{aligned}\label{eq:mobiusdilation}
\end{equation}
The terms proportional to $L_{\pm1}$ have zero expectation value because $\ket{\psi_\beta}$ is invariant under rotations. The coefficient of $\bar L_0$ in the antiholomorphic sector is the same as that of $L_0$. For $D=L_0+\bar L_0$, we thus obtain
\begin{equation}
 \langle UDU^\dagger\rangle_\beta=\lambda\langle D\rangle_\beta,\qquad \lambda\coloneqq\frac{1+|z_0|^2}{1-|z_0|^2}.\label{eq:mobiusenergy}
\end{equation}
Since $H_{\rm bulk}(\beta)-E_{\rm vac}=(2\pi/\beta)D$, we can now express the exponent in Eq.~\eqref{eq:annulusjensen} in terms of the bulk excitation energy. Together with the norm bound~\eqref{eq:pantsnormbound}, this proves Eq.~\eqref{eq:overlap}.

\section{Geometry of the replica annulus}\label{sm:canonicalgeometry}

We now show that $\lambda\ell<3.81$ for the annulus in Eq.~\eqref{eq:suppannulusevolution} at $x=1/2$. By symmetry, the three caps that make up the complement of $\Omega_\circ$ have the same angular radius $\theta$ on the sphere. This angle determines both the width $\ell$ of the annulus and the factor $\lambda$ in Eq.~\eqref{eq:mobiusenergy}. We will see that $\lambda\ell$ decreases with $\theta$, so we need a lower bound on $\theta$.

On the replica sphere, rotation by $2\pi/3$ permutes the three holes. Under $w=t^3$, they project to a single disk whose rim $|w-\sqrt2|=1$ meets the equator $|w|=1$ orthogonally. We now use a different reflection from the one in Sec.~\ref{sm:reflection}. Reflection across the equator $|w|=1$ lifts to $t\mapsto1/\bar t$, which preserves each hole and exchanges $0$ and $\infty$. By uniqueness of circular uniformization, the rotation and the equatorial reflection extend to the round sphere. We choose the round coordinate, also denoted by $t$, so that the uniformizing map fixes $0$ and $\infty$ and the reflection acts by inversion in the unit circle. Each cap is then centered on the equator, and the rotation permutes the caps as shown below.
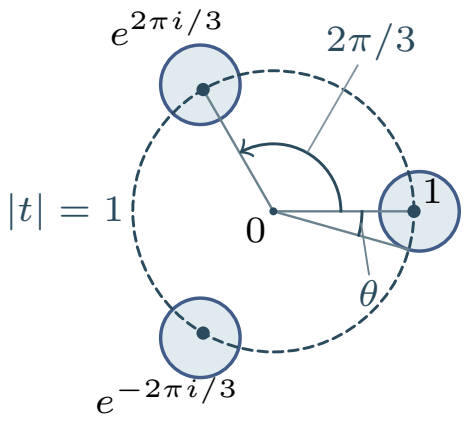
\begin{equation}
 \vcenter{\hbox{\begin{tikzpicture}[x=9.3mm,y=9.3mm,line cap=round,line join=round,font=\scriptsize]
  \def\capangle{15.7783}
  \pgfmathsetmacro{\capcenter}{1/cos(\capangle)}
  \pgfmathsetmacro{\capradius}{tan(\capangle)}
  \foreach \azimuth in {0,120,240}{
    \draw[fill=replicaHalfFill!65!white,draw=replicaRimInk,line width=.65pt]
      (\azimuth:\capcenter) circle[radius=\capradius];
  }
  \draw[replicaInk,dash pattern=on 1.8pt off 1.1pt,line width=.55pt] (0,0) circle[radius=1];
  \node[anchor=east,inner sep=1.4pt,text=replicaInk] at (-1,0) {$|t|=1$};
  \draw[replicaInk!70,line width=.45pt] (120:1)--(0,0)--(0:1);
  \draw[replicaInk!70,line width=.45pt] (0,0)--(-\capangle:1);
  \draw[replicaInk,->,line width=.55pt] (0:.48) arc[start angle=0,end angle=120,radius=.48];
  \draw[replicaInk!60,line width=.35pt] (60:.49)--(60:1.20);
  \node[text=replicaInk,inner sep=.3pt] at (60:1.39) {$2\pi/3$};
  \draw[replicaInk,line width=.55pt] (-\capangle:.63) arc[start angle=-\capangle,end angle=0,radius=.63];
  \draw[replicaInk!70,line width=.35pt] (-8:.63)--(.68,-.45);
  \node[below,inner sep=.8pt,text=replicaInk] at (.68,-.45) {$\theta$};
  \foreach \azimuth in {0,120,240}{\fill[replicaInk] (\azimuth:1) circle[radius=1.25pt];}
  \fill[replicaInk] (0,0) circle[radius=.75pt];
  \node[below left,inner sep=1.1pt] at (0,0) {$0$};
  \node[above right,inner sep=1.3pt] at (0:1) {$1$};
  \node[inner sep=.3pt] at (120:1.51) {$e^{2\pi i/3}$};
  \node[inner sep=.3pt] at (240:1.51) {$e^{-2\pi i/3}$};
 \end{tikzpicture}}}
 \qquad
 t\longmapsto e^{2\pi i/3}t.
 \label{eq:equatorialcaps}
\end{equation}
Along the equator, adjacent cap centers are separated by $2\pi/3$. Since the caps are disjoint, $\theta<\pi/3$.

To bound $\theta$ from below, we evaluate the same harmonic measure in two different coordinates. We can compute it exactly in the replica coordinate and bound it in terms of $\theta$ in the round coordinate. We consider the half of the surface with $|t|<1$. Brownian motion starting at $0$ exits this region through one of the three rims or the exposed part of the equator. The harmonic measure of a given rim at $0$ is the probability of exiting through that rim. By conformal invariance, the uniformizing map leaves this probability unchanged.

Let $\Pr_0$ denote probabilities for Brownian motion starting at the origin. We first consider a single circular arc $\Gamma$ that meets the unit circle orthogonally at $e^{\pm i\alpha}$, with $0<\alpha<\pi/2$. A path from $0$ must hit $\Gamma$ before it can exit the disk through the shorter arc $E$ between these endpoints. Once the path hits $\Gamma$, we let it continue until it exits the disk. Reflection in $\Gamma$ fixes the point of first contact and exchanges $E$ with the rest of the unit circle, as illustrated by the dashed paths. By the strong Markov property and conformal invariance of harmonic measure~\cite{LawlerBM}, the conditional probability of exiting through $E$ is $1/2$. By rotational symmetry, Brownian motion starting at the origin exits the unit disk uniformly along its boundary. Thus
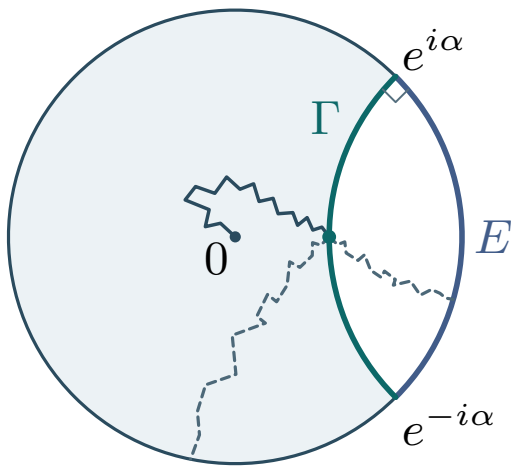
\begin{equation}
 \vcenter{\hbox{\begin{tikzpicture}[x=15mm,y=15mm,line cap=round,line join=round,font=\small,
   sample path/.style={draw=replicaInk,line width=.65pt},
   continuation/.style={draw=replicaInk!84,line width=.6pt,dash pattern=on 1.6pt off 1.15pt}]
  \def\arcangle{45}
  \pgfmathsetmacro{\arcctr}{1/cos(\arcangle)}
  \pgfmathsetmacro{\arcrad}{tan(\arcangle)}
  \coordinate (upper) at (\arcangle:1);
  \coordinate (lower) at (-\arcangle:1);
  \coordinate (hit) at ({\arcctr-\arcrad},0);
  \fill[replicaHalfFill!40!white] (0,0) circle[radius=1];
  \path[fill=white] (lower) arc[start angle=-\arcangle,end angle=\arcangle,radius=1] arc[start angle={90+\arcangle},end angle={270-\arcangle},radius=\arcrad] -- cycle;
  \draw[replicaInk,line width=.6pt] (upper) arc[start angle=\arcangle,end angle={360-\arcangle},radius=1];
  \draw[replicaRimInk,line width=1.05pt] (lower) arc[start angle=-\arcangle,end angle=\arcangle,radius=1];
  \draw[replicaCutInk,line width=1.05pt] (upper) arc[start angle={90+\arcangle},end angle={270-\arcangle},radius=\arcrad];
  \draw[replicaInk!80,line width=.37pt] (upper) ++({-cos(\arcangle)*.080},{-sin(\arcangle)*.080}) -- ++({sin(\arcangle)*.080},{-cos(\arcangle)*.080}) -- ++({cos(\arcangle)*.080},{sin(\arcangle)*.080});
  \draw[sample path] (0,0)--(-.065,.060)--(-.132,.045)--(-.115,.120)--(-.221,.163)--(-.175,.222)--(-.090,.192)--(-.038,.264)--(.021,.210)--(.081,.234)--(.105,.156)--(.167,.170)--(.189,.102)--(.254,.107)--(.275,.051)--(.317,.085)--(.342,.030)--(.382,.043)--(hit);
  \draw[continuation] (hit)--(.451,-.034)--(.483,-.022)--(.489,-.071)--(.541,-.104)--(.570,-.079)--(.597,-.147)--(.644,-.179)--(.658,-.151)--(.706,-.188)--(.697,-.213)--(.773,-.195)--(.816,-.257)--(.865,-.232)--(.903,-.249)--(.928,-.270)--(-16:1);
  \draw[continuation] (hit)--(.3773,-.0366)--(.3409,-.0254)--(.3397,-.0825)--(.2850,-.1345)--(.2400,-.1099)--(.2289,-.2132)--(.1824,-.2863)--(.1425,-.2539)--(.0952,-.3502)--(.1329,-.3805)--(-.0133,-.4341)--(.0030,-.6063)--(-.1309,-.6527)--(-.1668,-.7701)--(-.1577,-.8729)--(-.1969,-.9804);
  \fill[replicaInk] (0,0) circle[radius=1.05pt] node[below left,inner sep=1pt,text=black] {$0$};
  \fill[replicaCutInk] (hit) circle[radius=1.3pt];
  \node[anchor=south east,inner sep=1.2pt,text=replicaCutInk] at (.50,.42) {$\Gamma$};
  \node[anchor=west,inner sep=2pt,text=replicaRimInk] at (0:1) {$E$};
  \node[above right,inner sep=1pt] at (upper) {$e^{i\alpha}$};
  \node[below right,inner sep=1pt] at (lower) {$e^{-i\alpha}$};
 \end{tikzpicture}}}
 \qquad
 \Pr\nolimits_0(\text{hit }\Gamma\text{ before exit})=2\Pr\nolimits_0(\text{exit on }E)=\frac{2\alpha}{\pi}.
 \label{eq:singlehit}
\end{equation}

To compute the harmonic measure in the replica coordinate, we first pass to the quotient $w=t^3$. Let $u(w)$ denote the harmonic measure of the arc $|w-\sqrt2|=1$ in the domain $|w|<1$, $|w-\sqrt2|>1$. Away from the endpoints $e^{\pm i\pi/4}$, it satisfies the Dirichlet boundary conditions $u=1$ on the arc and $u=0$ on the rest of the boundary. The pullback $u(t^3)$ is harmonic even at the branch point $t=0$ and takes the value $1$ on all three rims. Thus Eq.~\eqref{eq:singlehit} with $\alpha=\pi/4$ gives $u(0)=1/2$. By $\mathbb Z_3$ symmetry, each rim $\Gamma$ accounts for one third of this probability,
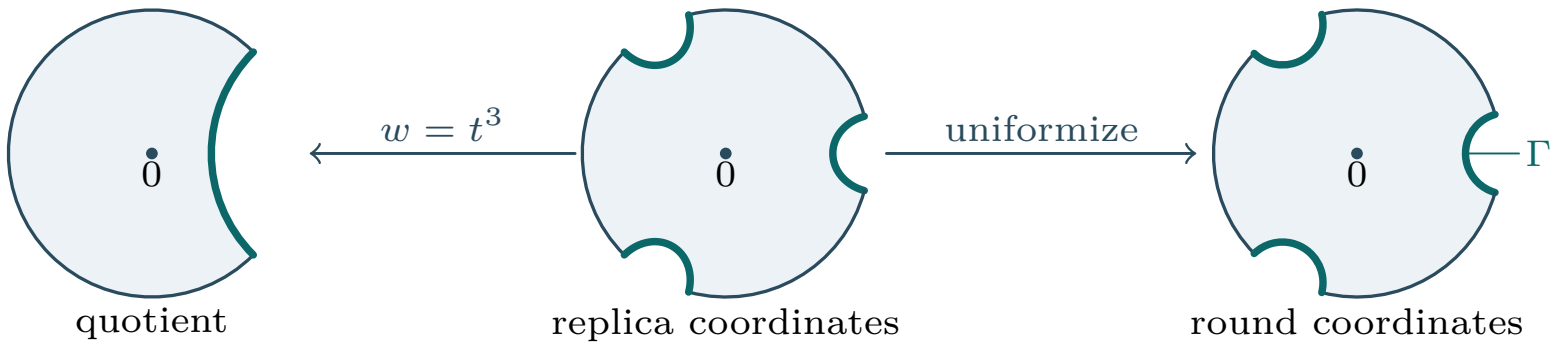
\begin{equation}
 \begin{gathered}
 \vcenter{\hbox{\begin{tikzpicture}[x=27pt,y=27pt,line cap=round,line join=round,font=\scriptsize,
  exposed/.style={draw=replicaInk,line width=.62pt},
  rim/.style={draw=replicaCutInk,line width=1.4pt}]
  \def\markedzero{\fill[replicaInk] (0,0) circle[radius=1.1pt]; \node[below,inner sep=1.4pt] at (0,0) {$0$};}
  \def\roundrim#1{%
    \pgfmathsetmacro{\rimradius}{tan(#1)}
    \def\innerarc{(#1:1) arc[start angle={90+#1},end angle={270-#1},radius=\rimradius]}
    \path[fill=white] \innerarc -- ({-#1}:1.06) arc[start angle={-#1},end angle={#1},radius=1.06]--cycle;
    \draw[rim] \innerarc;
  }
  \begin{scope}
    \fill[replicaHalfFill!40!white] (0,0) circle[radius=1];
    \draw[exposed] (45:1) arc[start angle=45,end angle=315,radius=1];
    \roundrim{45}\markedzero
    \node[below,inner sep=2pt] at (0,-1) {quotient};
  \end{scope}
  \draw[replicaInk,->,line width=.55pt] (2.95,0)--(1.10,0) node[midway,above,inner sep=2.1pt] {$w=t^3$};
  \begin{scope}[shift={(4,0)}]
    \fill[replicaHalfFill!40!white] (0,0) circle[radius=1];
    \tikzset{declare function={rimrad(\a)=(3+2*sqrt(2)*cos(\a))^(1/6); rimarg(\a)=atan2(sin(\a),sqrt(2)+cos(\a))/3;}}
    \def\originalrim{plot[variable=\a,domain=135:225,samples=43] ({rimrad(\a)*cos(rimarg(\a))},{rimrad(\a)*sin(rimarg(\a))})}
    \foreach \azimuth in {0,120,240}{
      \begin{scope}[rotate=\azimuth]
        \draw[exposed] (15:1) arc[start angle=15,end angle=105,radius=1];
        \path[fill=white] \originalrim -- (-15:1.06) arc[start angle=-15,end angle=15,radius=1.06]--cycle;
        \draw[rim] \originalrim;
      \end{scope}
    }
    \markedzero
    \node[below,inner sep=2pt] at (0,-1) {replica coordinates};
  \end{scope}
  \draw[replicaInk,->,line width=.55pt] (5.12,0)--(7.28,0) node[midway,above,inner sep=2.1pt] {uniformize};
  \begin{scope}[shift={(8.4,0)}]
    \def\semispan{15.7783}
    \fill[replicaHalfFill!40!white] (0,0) circle[radius=1];
    \foreach \azimuth in {0,120,240}{
      \begin{scope}[rotate=\azimuth]
        \draw[exposed] (\semispan:1) arc[start angle=\semispan,end angle={120-\semispan},radius=1];
        \roundrim{\semispan}
      \end{scope}
    }
    \markedzero
    \draw[replicaCutInk,line width=.36pt] ({1/cos(\semispan)-tan(\semispan)},0)--(1.13,0);
    \node[anchor=west,inner sep=1pt,text=replicaCutInk] at (1.13,0) {$\Gamma$};
    \node[below,inner sep=2pt] at (0,-1) {round coordinates};
  \end{scope}
 \end{tikzpicture}}}
 \\[3pt]
 \Pr\nolimits_0(\text{hit a rim before the exposed equator})=\tfrac12,
 \qquad \Pr\nolimits_0(\text{hit }\Gamma\text{ first})=\tfrac16 .
 \end{gathered}
 \label{eq:threehit}
\end{equation}
If we fill the other two holes in $\Omega_\circ$, some paths that would have stopped at their rims can now reach $\Gamma$, as shown below. The hitting probability therefore increases strictly. By Eq.~\eqref{eq:singlehit} with $\alpha=\theta$, the new probability is $2\theta/\pi$, which gives
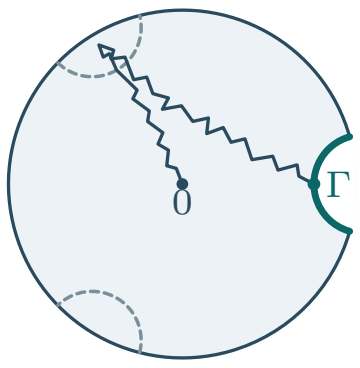
\begin{equation}
 \vcenter{\hbox{\begin{tikzpicture}[x=11.5mm,y=11.5mm,line cap=round,line join=round,font=\scriptsize]
  \def\anglecap{15.7783}
  \pgfmathsetmacro{\arcrad}{tan(\anglecap)}
  \pgfmathsetmacro{\tip}{1/cos(\anglecap)-\arcrad}
  \def\capedge{(\anglecap:1) arc[start angle={90+\anglecap},end angle={270-\anglecap},radius=\arcrad]}
  \fill[replicaHalfFill!40!white] (0,0) circle[radius=1];
  \path[fill=white] \capedge arc[start angle=-\anglecap,end angle=\anglecap,radius=1]--cycle;
  \draw[replicaInk,line width=.62pt] (\anglecap:1) arc[start angle=\anglecap,end angle={360-\anglecap},radius=1];
  \foreach \azimuth in {120,240}{\begin{scope}[rotate=\azimuth]\draw[replicaInk!62,dash pattern=on 1.5pt off 1.1pt,line width=.65pt] \capedge;\end{scope}}
  \draw[replicaCutInk,line width=1.3pt] \capedge;
  \draw[replicaInk,line width=.62pt] (0,0)--(-.035,.09)--(-.09,.105)--(-.08,.195)--(-.14,.23)--(-.112,.295)--(-.20,.36)--(-.19,.42)--(-.285,.49)--(-.26,.54)--({-.5*\tip},{.8660254*\tip})--(-.42,.75)--(-.455,.73)--(-.48,.80)--(-.395,.77)--(-.41,.72)--(-.33,.73)--(-.28,.60)--(-.205,.615)--(-.17,.52)--(-.08,.495)--(-.115,.43)--(-.005,.45)--(.06,.36)--(.15,.38)--(.14,.29)--(.235,.325)--(.28,.24)--(.36,.26)--(.40,.14)--(.52,.16)--(.55,.08)--(.66,.11)--(.67,.045)--(\tip,0);
  \fill[replicaInk] (0,0) circle[radius=1.1pt] node[below,inner sep=1pt] {$0$};
  \fill[replicaCutInk] (\tip,0) circle[radius=1.2pt] node[right,inner sep=2pt] {$\Gamma$};
 \end{tikzpicture}}}
 \qquad
 \underbrace{\frac{1}{6}}_{\text{three rims}}
 <\underbrace{\frac{2\theta}{\pi}}_{\text{only }\Gamma}
 \quad\Longrightarrow\quad \theta>\frac{\pi}{12}.
 \label{eq:brownianangle}
\end{equation}

To recover $\ell$ and $\lambda$ from $\theta$, we return to the annulus in Eq.~\eqref{eq:suppannulusevolution}. We fill the upper hole with the vacuum and project stereographically from the center of the cap bounded by the outer rim. We rescale the disk to unit radius and rotate it so that the center of the remaining hole lies on the positive real axis. A point at angular distance $\varphi$ from the antipode of the projection point maps to a radius proportional to $\tan(\varphi/2)$. The outer rim is at $\varphi=\pi-\theta$. The centers of the two caps are separated by $2\pi/3$, so the remaining cap is centered at $\varphi=\pi/3$. Its rim crosses the meridian through the two centers at $\varphi=\pi/3\pm\theta$. The corresponding real intercepts $z_\pm$ are
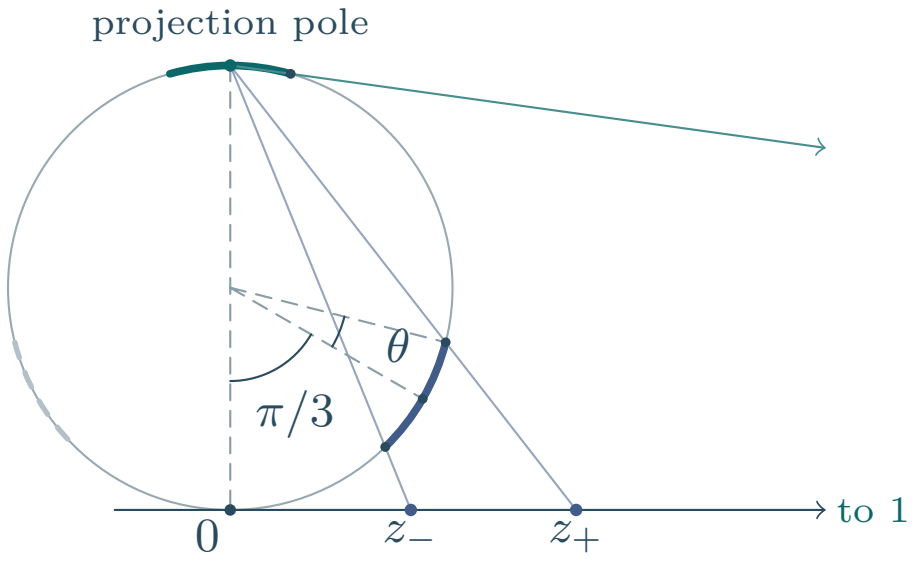
\begin{equation}
 \vcenter{\hbox{\begin{tikzpicture}[x=1.47cm,y=1.47cm,line cap=round,line join=round,font=\small]
  \def\capangle{15.7783}
  \pgfmathsetmacro{\leftprojection}{2*tan((60-\capangle)/2)}
  \pgfmathsetmacro{\rightprojection}{2*tan((60+\capangle)/2)}
  \pgfmathsetmacro{\outerprojection}{2/tan(\capangle/2)}
  \coordinate (O) at (0,0);
  \coordinate (P) at (0,1);
  \coordinate (A) at (0,-1);
  \coordinate (C) at (-30:1);
  \coordinate (D) at ({-30-\capangle}:1);
  \coordinate (F) at ({-30+\capangle}:1);
  \coordinate (E) at ({90-\capangle}:1);
  \draw[replicaInk!48,thin] (O) circle[radius=1];
  \draw[replicaInk!35,dashed,line width=1pt] ({-150-\capangle}:1) arc[start angle={-150-\capangle},end angle={-150+\capangle},radius=1];
  \draw[replicaCutInk,line width=1.45pt] ({90-\capangle}:1) arc[start angle={90-\capangle},end angle={90+\capangle},radius=1];
  \draw[replicaRimInk,line width=1.45pt] (D) arc[start angle={-30-\capangle},end angle={-30+\capangle},radius=1];
  \draw[replicaCutInk!75,thin,->] (P) -- (2.68,{1-2*2.68/\outerprojection});
  \draw[replicaRimInk!55,thin] (P) -- (\leftprojection,-1) (P) -- (\rightprojection,-1);
  \draw[replicaInk!55,densely dashed,thin] (P) -- (A) (O) -- (C) (O) -- (F);
  \draw[replicaInk,thin] (-90:.42) arc[start angle=-90,end angle=-30,radius=.42];
  \node[inner sep=.3pt,text=replicaInk] at (-63:.64) {$\pi/3$};
  \draw[replicaInk,thin] (-30:.53) arc[start angle=-30,end angle={-30+\capangle},radius=.53];
  \node[inner sep=.3pt,text=replicaInk] at (-19:.80) {$\theta$};
  \draw[replicaInk,thin,->] (-.52,-1) -- (2.68,-1);
  \node[anchor=west,text=replicaCutInk,font=\scriptsize,inner sep=1pt] at (2.70,-1) {to $1$};
  \foreach \pt in {C,D,F,E}{\fill[replicaInk] (\pt) circle[radius=.022];}
  \fill[replicaCutInk] (P) circle[radius=.028] node[above=1pt,text=replicaInk,font=\scriptsize] {projection pole};
  \fill[replicaInk] (A) circle[radius=.026] node[below left,inner sep=1.8pt] {$0$};
  \foreach \x/\name in {\leftprojection/{z_-},\rightprojection/{z_+}}{\fill[replicaRimInk] (\x,-1) circle[radius=.028] node[below,inner sep=2pt,text=replicaInk] {$\name$};}

 \end{tikzpicture}}}\qquad
 \begin{aligned}
 z_{\pm}&=\frac{\tan(\pi/6\pm\theta/2)}{\tan[(\pi-\theta)/2]}\\[2pt]
 &=\tan(\theta/2)\tan(\pi/6\pm\theta/2).
 \end{aligned}
 \label{eq:holemap}
\end{equation}

The outer rim meets the positive real axis at $z=1$, beyond the range of the drawing. In this orientation, the disk automorphism $m$ in Eq.~\eqref{eq:diskautomorphism} has real $z_0>0$ and preserves the real axis. It maps the inner circle $|z|=r$ of the concentric annulus to the projected rim. We can therefore determine $r$ and $z_0$ from the images of $\pm r$.
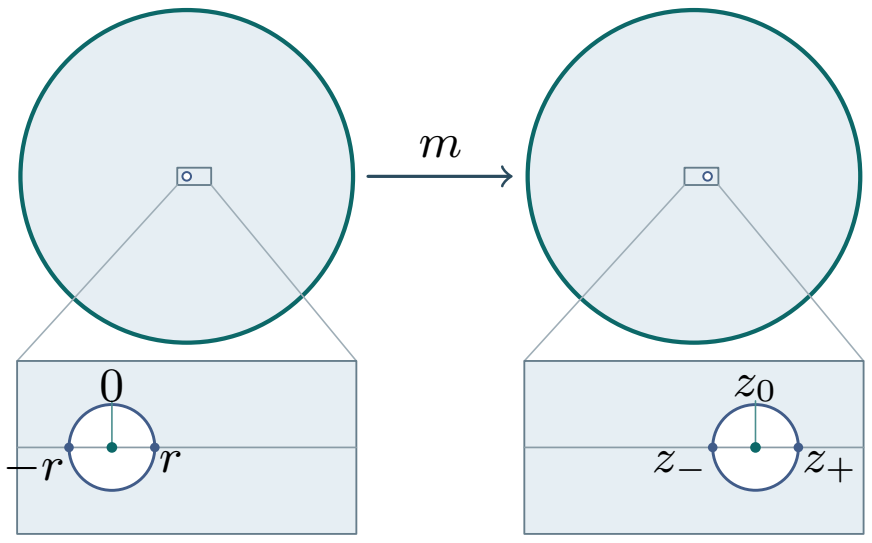
\begin{equation}
 \vcenter{\hbox{\begin{tikzpicture}[x=11.0mm,y=11.0mm,line cap=round,line join=round,font=\small]
  \def\capangle{15.7783}
  \pgfmathsetmacro{\zminus}{tan(\capangle/2)*tan(30-\capangle/2)}
  \pgfmathsetmacro{\zplus}{tan(\capangle/2)*tan(30+\capangle/2)}
  \pgfmathsetmacro{\qminus}{(1+\zminus)/(1-\zminus)}
  \pgfmathsetmacro{\qplus}{(1+\zplus)/(1-\zplus)}
  \pgfmathsetmacro{\qorigin}{sqrt(\qplus*\qminus)}
  \pgfmathsetmacro{\qradius}{sqrt(\qplus/\qminus)}
  \pgfmathsetmacro{\mappedorigin}{(\qorigin-1)/(\qorigin+1)}
  \pgfmathsetmacro{\holeradius}{(\qradius-1)/(\qradius+1)}
  \pgfmathsetmacro{\imagecenter}{(\zplus+\zminus)/2}
  \pgfmathsetmacro{\imageradius}{(\zplus-\zminus)/2}
  \tikzset{unit rim/.style={fill=replicaHalfFill!52!white,draw=replicaCutInk,line width=.8pt},
           hole rim/.style={fill=white,draw=replicaRimInk,line width=.55pt},
           window/.style={draw=replicaInk!72,line width=.35pt}}
  \foreach \offset/\cen/\rad/\mark/\leftlab/\rightlab/\midlab in
     {0/0/\holeradius/0/{-r}/{r}/{0},3.05/\imagecenter/\imageradius/\mappedorigin/{z_-}/{z_+}/{z_0}}{
   \begin{scope}[shift={(\offset,0)}]
    \draw[unit rim] (0,0) circle[radius=1];
    \draw[hole rim,line width=.37pt] (\cen,0) circle[radius=\rad];
    \draw[window] (-.057,-.052) rectangle (.147,.052);
    \draw[replicaInk!45,line width=.3pt] (-.057,-.052)--(-1.02,-1.11) (.147,-.052)--(1.02,-1.11);
    \begin{scope}[shift={(0,-1.63)}]
     \draw[window,fill=replicaHalfFill!52!white] (-1.02,-.52) rectangle (1.02,.52);
     \draw[hole rim] ({10*(\cen-.045)},0) circle[radius={10*\rad}];
     \draw[replicaInk!55,line width=.32pt] (-1.02,0)--(1.02,0);
     \fill[replicaRimInk] ({10*(\cen-\rad-.045)},0) circle[radius=.9pt] node[below left,inner sep=.6pt,text=black] {$\leftlab$};
     \fill[replicaRimInk] ({10*(\cen+\rad-.045)},0) circle[radius=.9pt] node[below right,inner sep=.6pt,text=black] {$\rightlab$};
     \draw[replicaCutInk!75,line width=.3pt] ({10*(\mark-.045)},0)--({10*(\mark-.045)},.28);
     \fill[replicaCutInk] ({10*(\mark-.045)},0) circle[radius=1pt];
     \node[anchor=south,inner sep=.4pt] at ({10*(\mark-.045)},.26) {$\midlab$};
    \end{scope}
   \end{scope}}
  \draw[->,replicaInk,line width=.6pt] (1.09,0)--(1.96,0) node[midway,above,text=black] {$m$};
 \end{tikzpicture}}}
 \qquad
 \begin{gathered}
 r=e^{-\ell},\qquad m(0)=z_0,\\[2pt]
 m(\pm r)=z_\pm .
 \end{gathered}\label{eq:annulusmap}
\end{equation}
The two insets show the inner circles at the same magnification. To solve for $r$ and $z_0$, we use the coordinate $q(z)\coloneqq(1+z)/(1-z)$, for which $q(m(z))=q(z_0)q(z)$. Since $q(-r)=1/q(r)=\tanh(\ell/2)$, the endpoint conditions in Eq.~\eqref{eq:annulusmap} and the intercepts in Eq.~\eqref{eq:holemap} give
\begin{equation}
 q(z_0)\tanh(\ell/2)=\cos\theta+\frac{\sin\theta}{\sqrt{3}},\qquad
 \frac{\tanh(\ell/2)}{q(z_0)}=\cos\theta-\frac{\sin\theta}{\sqrt{3}}.\label{eq:annulusparameters}
\end{equation}
The product of these two equations fixes $\tanh^2(\ell/2)$. Their sum determines $\lambda$ because $q(z_0)+q(z_0)^{-1}=2\lambda$ by Eq.~\eqref{eq:mobiusenergy}. We obtain
\begin{equation}
 \cosh(\ell/2)=\frac{\sqrt{3}}{2\sin\theta},\qquad \lambda\tanh(\ell/2)=\cos\theta.\label{eq:annulusangle}
\end{equation}
The first relation shows that $\ell$ decreases with $\theta$. Since $y\coth y$ increases with $y>0$, the second implies that $\lambda\ell=\cos\theta\,\ell\coth(\ell/2)$ also decreases with $\theta$. At $\theta=\pi/12$, the product is $3.801395\ldots$. Equation~\eqref{eq:brownianangle} therefore gives $\lambda\ell<3.81$.

\section{R\'enyi mutual information in the symmetric orbifold}\label{sm:orbifold}

\subsection{Dependence on the cross ratio}\label{sm:crossratio}

We first extend the entropy bound~\eqref{eq:bound} to arbitrary cross ratios $0<x<1$. For the symmetric orbifold, this will give a lower bound on $\mi(x)$ with the correct leading behavior at large $N$. For three replicas, the four-point function of the twist and antitwist fields $\mathcal T_3$ and $\widetilde{\mathcal T}_3$ is~\cite{CCT}
\begin{equation}
 G(x)\coloneqq\bigl\langle\mathcal T_3(0)\,\widetilde{\mathcal T}_3(x)\,\mathcal T_3(1)\,\widetilde{\mathcal T}_3(\infty)\bigr\rangle=x^{-4c/9}e^{2\mi(x)}.\label{eq:twistfourpoint}
\end{equation}
In radial quantization, reflection positivity gives an expansion of $G(x)$ in powers of $x$ with nonnegative coefficients~\cite{CasiniRP,Blanco}. Each power is convex in $\log x$, and hence so is $G(x)$. By crossing symmetry, $G(x)=G(1-x)$. Since $\log(1/2)$ lies between $\log x$ and $\log(1-x)$, convexity and Eq.~\eqref{eq:twistfourpoint} imply
\begin{equation}
 G(1/2)\leq G(x)\qquad\Longleftrightarrow\qquad \mi(1/2)\leq\mi(x)-\tfrac{2c}{9}\log(2x).\label{eq:crossingmi}
\end{equation}
Substitution in the entropy bound~\eqref{eq:bound} gives
\begin{equation}
 s_B(T)\geq-\mi(x)-1.27c+\tfrac{2c}{9}\log(2x).\label{eq:crossbound}
\end{equation}
The right-hand side is largest at $x=1/2$. For a boundary of known entropy, the same inequality gives a lower bound on $\mi(x)$ at every $x$.

\subsection{Upper bound on the sum over covers}\label{sm:covers}

To derive the upper bounds in Eq.~\eqref{eq:orbifoldcoverbound}, we compare the symmetric orbifold with $N$ independent Ising models. For $n$ replicas, the surface $\Sigma_g$ associated with two intervals has genus $g=n-1$. A single interval gives a sphere, so the normalized replica ratio is $e^{g I^{(n)}(x)}=Z(\Sigma_g)Z(\bb{S}^2)^{n-2}$ up to a Weyl factor. This factor cancels in the comparison because the two theories have the same central charge.

The orbifold partition function on $\Sigma_g$ is a sum over unramified $N$-sheeted covers. Each homomorphism $\varphi:\pi_1(\Sigma_g)\to S_N$ contributes $Z_{\rm Ising}(Y_\varphi)/N!$, where $Y_\varphi$ is the corresponding cover~\cite{Bantay}. On the sphere, only the trivial cover contributes, so $Z_{\rm orb}(\bb{S}^2)=Z_{\rm Ising}(\bb{S}^2)^N/N!$. Let $I^{(n)}(x)$ denote the R\'enyi mutual information of the orbifold. Upon dividing by the normalized replica ratio for $N$ independent copies, we obtain
\begin{equation}
 \exp\!\left\{g\big[I^{(n)}(x)-N I^{(n)}_{\rm Ising}(x)\big]\right\}=\frac{1}{(N!)^g}\sum_{\varphi:\pi_1(\Sigma_g)\to S_N}\frac{Z_{\rm Ising}(Y_\varphi)}{Z_{\rm Ising}(\Sigma_g)^N}.\label{eq:gauging}
\end{equation}

We will show that each cover contributes at most as much as the trivial cover, which consists of $N$ disjoint copies of $\Sigma_g$. To see why, we cut the cover into pieces whose geometry is independent of $\varphi$. We place the four branch points at $\pm\sqrt{x}\pm i\sqrt{1-x}$, with twists and antitwists alternating clockwise from the upper left. Each quadrant contains one branch point and lifts to a disk in $\Sigma_g$. Since the cover is unramified, the preimage of this disk in $Y_\varphi$ consists of $N$ disjoint disks.

We choose a metric on the sphere that is invariant under reflection in both axes, smooth away from the branch points $z_i$, and equal to $|z-z_i|^{2/n-2}|dz|^2$ near each $z_i$. Its pullback to $\Sigma_g$ is smooth because it becomes $n^2|dt|^2$ in the local coordinate $z-z_i=t^n$. We equip every cover $Y_\varphi$ with the pullback of this metric.

We now cut $Y_\varphi$ along the preimage of the imaginary axis. The two halves prepare states whose inner product is $Z_{\rm Ising}(Y_\varphi)$. By Cauchy--Schwarz, $|Z_{\rm Ising}(Y_\varphi)|^2$ is bounded by the product of their squared norms. For each norm, we sew the corresponding half to its own mirror, so the reflection need not be a symmetry of $Y_\varphi$. We repeat the argument on each double along the preimage of the real axis and obtain
\begin{equation}
 |Z_{\rm Ising}(Y_\varphi)|^4\leq\prod_{j=1}^4 Z_{\rm Ising}(\widehat Q_j).\label{eq:coversewing}
\end{equation}
Here $\widehat Q_j$ is the closed surface obtained from the part of $Y_\varphi$ above the quadrant $Q_j$ by successive reflection across the imaginary and real axes. For $n=3$, the first sewing turns each of the $N$ disks and its mirror into a pair of pants. The black dots in the diagram mark the insertion points of the twist and antitwist fields on the base sphere.
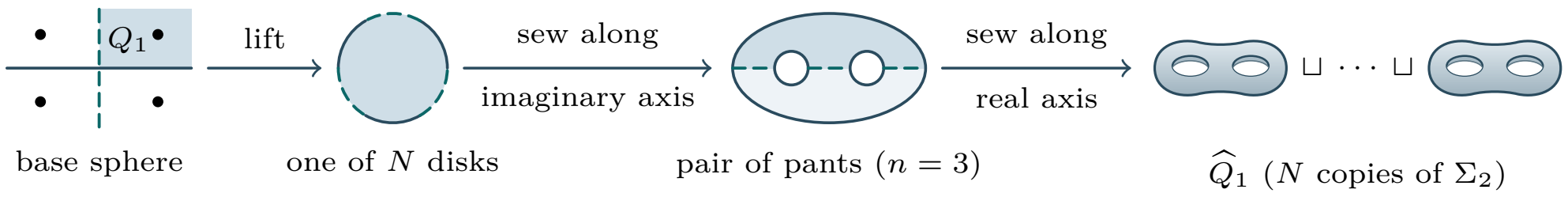
\begin{equation}
 \vcenter{\hbox{\begin{tikzpicture}[x=1pt,y=1pt,line cap=round,line join=round,font=\scriptsize]
 \tikzset{real edge/.style={draw=replicaInk,line width=.68pt},imaginary edge/.style={draw=replicaCutInk,densely dashed,line width=.72pt},sewing arrow/.style={->,draw=replicaInk,line width=.65pt}}
 \fill[replicaHalfFill] (0,0) rectangle (22,14);
 \draw[real edge] (-22,0)--(22,0);
 \draw[imaginary edge] (0,-14)--(0,14);
 \foreach \x in {-14,14}{\foreach \y in {-8,8}{\fill[black] (\x,\y) circle[radius=1.3pt];}}
 \node[above=0pt] at (7,0) {$Q_1$};
 \node[below=2pt] at (0,-14) {base sphere};
 \draw[sewing arrow] (26,0)--(53,0) node[midway,above=1pt] {lift};
 \begin{scope}[shift={(70,0)}]
  \fill[replicaHalfFill] (0,0) circle[radius=13pt];
  \foreach \ang in {0,120,240}{
   \draw[real edge] (\ang:13) arc[start angle=\ang,delta angle=60,radius=13pt];
   \draw[imaginary edge] ({\ang+60}:13) arc[start angle={\ang+60},delta angle=60,radius=13pt];}
  \node[below=2pt] at (0,-14) {one of $N$ disks};
 \end{scope}
 \draw[sewing arrow] (87,0)--(146,0) node[midway,above=1pt] {sew along} node[midway,below=1pt] {imaginary axis};
 \begin{scope}[shift={(174,0)}]
  \fill[replicaHalfFill!35!white] (0,0) ellipse [x radius=23pt,y radius=13pt];
  \begin{scope}
   \clip (-24,0) rectangle (24,14);
   \fill[replicaHalfFill] (0,0) ellipse [x radius=23pt,y radius=13pt];
  \end{scope}
  \draw[real edge] (0,0) ellipse [x radius=23pt,y radius=13pt];
  \foreach \x in {-9,9}{\path[real edge,fill=white] (\x,0) circle[radius=4pt];}
  \draw[imaginary edge] (-23,0)--(-13,0) (-5,0)--(5,0) (13,0)--(23,0);
  \node[below=2pt] at (0,-14) {pair of pants ($n=3$)};
 \end{scope}
 \draw[sewing arrow] (201,0)--(246,0) node[midway,above=1pt] {sew along} node[midway,below=1pt] {real axis};
 \node[inner sep=0pt] at (300,0) {$\orbifoldReplicaSurface{2}\,\sqcup\,\cdots\,\sqcup\,\orbifoldReplicaSurface{2}$};
 \node[below=2pt] at (300,-14) {$\widehat Q_1$ ($N$ copies of $\Sigma_2$)};
 \end{tikzpicture}}}\label{eq:quadrantconstruction}
\end{equation}
In both steps, each disk is sewn only to its own images. A loop around the branch point in $Q_j$ induces an $n$-cycle $r$ on the replica sheets. Each reflection reverses the orientation of the loop, so the four monodromies are $r,r^{-1},r,r^{-1}$, just as on $\Sigma_g$. Since both reflections preserve the metric on the sphere, $\widehat Q_j$ consists of $N$ disjoint copies of $\Sigma_g$ with the same metric. Equation~\eqref{eq:coversewing} therefore gives $|Z_{\rm Ising}(Y_\varphi)|\leq Z_{\rm Ising}(\Sigma_g)^N$.

Since each ratio in Eq.~\eqref{eq:gauging} is at most one, we can bound the right-hand side by counting the homomorphisms $\varphi$. To evaluate the resulting bound $W_g\coloneqq |\operatorname{Hom}(\pi_1(\Sigma_g),S_N)|/(N!)^g$, we use the character formula for $S_N$~\cite{Eberhardt}. For the torus and the genus-two surface, we find
\begin{equation}
 W_1=\sum_{R\in\widehat{S_N}}1=p(N),\qquad W_2=N!\sum_{R\in\widehat{S_N}}\frac{1}{(\dim R)^2}\leq N!\,p(N).\label{eq:coverweights}
\end{equation}
Here $p(N)$ counts the partitions of $N$, which label the irreducible representations of $S_N$. From Eq.~\eqref{eq:gauging}, we obtain
\begin{equation}
 \begin{aligned}
 I^{(2)}(x)&\leq N I^{(2)}_{\rm Ising}(x)+\log p(N),\\
 2\mi(x)&\leq 2N I^{(3)}_{\rm Ising}(x)+\log[N!\,p(N)].
 \end{aligned}\label{eq:seedcomparison}
\end{equation}
At fixed $x$, the inequality $p(N)\leq 2^N$ makes the torus bound $O(N)$. At genus two, the extra factor of $N!$ gives $\mi(x)\leq\tfrac12\log(N!)+O(N)$. For the free orbifold boundary, $s_{\rm UV}=-\tfrac12\log(N!)$ and $c=N/2$. Since the terms proportional to $c$ in Eq.~\eqref{eq:crossbound} are only $O(N)$, this boundary gives the matching lower bound $\mi(x)\geq\tfrac12\log(N!)-O(N)$. Thus, we conclude that
\begin{equation}
 \mi(x)=\tfrac12\log(N!)+O(N)\qquad(N\to\infty,\ 0<x<1\text{ fixed}).\label{eq:orbifoldthirdgeneral}
\end{equation}


\begin{thebibliography}{99}
\bibitem{noteStripDerivative} Section~\ref{sm:energy} shows that the temperature derivative commutes with the long-strip limit after subtraction of the bulk contribution, so Eq.~\eqref{eq:s} agrees with the definition in Eq.~\eqref{eq:subtraction}.
\end{thebibliography}
\end{document}